\documentclass[11pt]{article}
\usepackage{amsmath,amsthm,nicefrac}
\usepackage{thm-restate}
\makeatletter
\ifdefined\newcounteralias
    \renewcommand*{\thmt@autorefsetup}{%
        \expandafter\let\csname\thmt@envname autorefname\endcsname\thmt@thmname}
\fi
\makeatother

\usepackage{amsfonts, amstext}
\usepackage{booktabs}

\usepackage{comment}

\usepackage{typearea}
\typearea{14}
\usepackage[font={small,it}]{caption}

\usepackage{setspace}
\usepackage[compact]{titlesec}
\usepackage{needspace}
\usepackage{enumitem}
\usepackage[breaklinks]{hyperref}
\hypersetup{colorlinks=true,%
    citebordercolor={.6 .6 .6},linkbordercolor={.6 .6 .6},%
    citecolor=blue,urlcolor=black,linkcolor=blue}

\usepackage[nameinlink,capitalise]{cleveref}
\Crefname{algocf}{Algorithm}{Algorithms}
\crefname{algocfline}{line}{lines}
\Crefname{ALC@unique}{Line}{Lines}
\Crefname{invariant}{Invariant}{Invariants}
\Crefname{claim}{Claim}{Claims}
\Crefname{subclaim}{Subclaim}{Subclaims}
\Crefname{observation}{Observation}{Observations}
\crefname{subappendix}{section}{sections}
\Crefname{subappendix}{Section}{Sections}
\newcounter{linearprogram}
\renewcommand{\thelinearprogram}{LP}
\Crefformat{linearprogram}{#2(#1)#3}

\usepackage{epsfig}
\usepackage{amssymb}

\usepackage{mathrsfs}
\usepackage{xspace}
\usepackage{soul}
\usepackage{latexsym}
\usepackage{bm}

\usepackage{framed}

\usepackage[dvipsnames]{xcolor}

\definecolor{DarkGray}{rgb}{0.66, 0.66, 0.66}
\definecolor{DarkPowderBlue}{rgb}{0.0, 0.2, 0.6}
\definecolor{fluorescentyellow}{rgb}{0.8, 1.0, 0.0}

\usepackage[ruled,vlined,linesnumbered,algonl]{algorithm2e}
\SetEndCharOfAlgoLine{}
\SetKwComment{Comment}{\footnotesize$\triangleright$\ }{}

\SetCommentSty{mycommfont}

\usepackage{algorithmic}
\usepackage{mathtools}

\allowdisplaybreaks

\newcounter{note}[section]

\sethlcolor{fluorescentyellow}

\newcommand{\initOneLiners}{%
    \setlength{\itemsep}{0pt}
    \setlength{\parsep }{0pt}
    \setlength{\topsep }{0pt}
}

\newtheorem{theorem}{Theorem}[section]
\newtheorem{lemma}[theorem]{Lemma}
\newtheorem{proposition}[theorem]{Proposition}

\newtheorem{observation}[theorem]{Observation}
\newtheorem{corollary}[theorem]{Corollary}

\theoremstyle{definition}

\theoremstyle{remark}

\makeatletter
\renewcommand{\theinvariant}{(I\@arabic\c@invariant)}
\makeatother

\newcommand{\floor}[1]{\left\lfloor #1 \right\rfloor}
\newcommand{\ceil}[1]{\left\lceil #1 \right\rceil}

\newcommand{\eps}{\varepsilon}
\renewcommand{\epsilon}{\varepsilon}

\newcommand{\EE}{\mathbb E}

\newcommand{\abs}[1]{\left\lvert #1 \right\rvert}

\newcommand{\eat}[1]{}

\usepackage{tikz}
\usetikzlibrary{arrows.meta,positioning,calc}

\newcommand{\opt}{\mathrm{OPT}}
\newcommand{\alg}{\mathrm{ALG}}

\newcommand{\purchaseBase}[1]{%
    \node[rootv, label={[lab]left:$r$}] (r) at (0.3,0.6) {};
    \node[stein] (a) at (1.0,1.45) {};
    \node[mterm] (b) at (0.55,2.3) {};
    \node[mterm] (u1) at (2.05,2.2) {};
    \node[mterm] (u2) at (2.05,0.95) {};
    \draw[sedge] (r)--(a)--(b); \draw[sedge] (a)--(u1); \draw[sedge] (a)--(u2);
    \ifnum#1=1
        \node[mterm] (v1) at (3.45,2.3) {};
        \node[mterm] (v2) at (4.0,1.45) {};
        \node[mterm] (v3) at (3.3,0.75) {};
    \else
        \node[unm] (v1) at (3.45,2.3) {};
        \node[unm] (v2) at (4.0,1.45) {};
        \node[unm] (v3) at (3.3,0.75) {};
    \fi
    \node[unm] (z) at (3.9,-0.45) {};
    \node[stein] (s) at (3.1,1.75) {};
    \draw[group] (1.65,0.35) rectangle (4.45,2.65);
    \node[lab, anchor=north east] at (4.3,2.5) {$J$};
}
\newcommand{\figPurchaseStep}{%
\begin{figure}[ht]
    \centering
    \begin{tikzpicture}[
        term/.style={circle, draw=black, inner sep=1.6pt},
        mterm/.style={term, fill=gray!60},
        unm/.style={term, fill=white},
        stein/.style={circle, fill=black, inner sep=0.9pt},
        rootv/.style={rectangle, fill=black, inner sep=2.3pt},
        sedge/.style={line width=0.8pt},
        buy/.style={line width=1.6pt},
        sblob/.style={fill=gray!12, draw=gray!60, rounded corners=14pt},
        group/.style={draw=black, densely dashed, rounded corners=12pt},
        lab/.style={font=\footnotesize},
    ]
    \begin{scope}
        \fill[sblob] (-0.2,0.05) rectangle (2.5,2.85);
        \node[lab, gray!70!black, anchor=south west] at (-0.2,2.85) {$S$};
        \purchaseBase{0}
        \node[lab] at (2.1,-1.0) {(a) group $J$ rings};
    \end{scope}
    \begin{scope}[xshift=6.0cm]
        \fill[sblob] (-0.2,0.05) rectangle (4.7,2.85);
        \node[lab, gray!70!black, anchor=south west] at (-0.2,2.85) {$S$};
        \purchaseBase{1}
        \draw[buy] (u1)--(s)--(v1); \draw[buy] (s)--(v2); \draw[buy] (u2)--(v3);
        \node[lab] at (2.1,-1.0) {(b) after the purchase};
    \end{scope}
    \end{tikzpicture}
    \caption{One purchase of~\Cref{alg:bounded}.
    Gray: marked terminals; white: unmarked terminals; shaded: $S$.
    When $J$ (dashed) rings, its unmarked members are connected to $S$ (thick), and all of $J$ becomes marked.}
    \label{fig:purchase-step}
\end{figure}}

\hypersetup{pdftitle={An Improved Steiner Tree Approximation Algorithm},pdfauthor={}}

\usepackage[showdeletions]{color-edits}
\addauthor[Ian]{ian}{orange}
\addauthor[GPT]{gpt}{red}
\addauthor[Aaron]{al}{purple}
\addauthor[Jason]{jz}{SeaGreen}
\addauthor[Nick]{nz}{Mulberry}
\addauthor[suppress]{claude}{red}
\begin{document}
    \title{An Improved Steiner Tree Approximation Algorithm}
    \author{Aaron Li\thanks{Harvard University. Email: \texttt{aaronli@college.harvard.edu}.} \and
    Jason Zeng\thanks{MIT. Email: \texttt{zjason@mit.edu}.} \and
    Ian Zhang\thanks{Duke University. Email: \texttt{ian.zhang@duke.edu}.} \and
    Shaohuan Zhang\thanks{MIT. Email: \texttt{niz3@mit.edu}.}}
    \date{\today}
    \pagenumbering{gobble}
    \maketitle
    \begin{abstract}
        In the Steiner tree problem we seek a minimum-cost tree spanning a prescribed set of terminals
in an undirected graph with positive edge costs.
We give a deterministic polynomial-time $1.288$-approximation algorithm,
improving on the $\ln 4 + \epsilon \approx 1.386$ guarantee of Byrka, Grandoni, Rothvo{\ss}, and Sanit\`a~\cite{BGRS13}.

Our proof first shows that it suffices to solve Steiner tree on instances where
the ratio between the maximum-cost edge and the minimum-cost edge in the terminal MST
is bounded by a constant.
On such instances, we design an LP-based randomized rounding algorithm
using a set partitioning LP for Steiner tree.
We remark that our analysis compares against the LP optimum, so we also show that the integrality gap of our LP relaxation for Steiner tree is at most $1.288$.

\medskip

\noindent\textbf{AI Usage.}
The improved algorithm for Steiner tree and its analysis resulted from interactions between the authors
and the OpenAI GPT-6.2 and 6.3 Astra models.
The arguments were then simplified and the main body of the paper was written by the human authors
collaboratively with GPT-6.2/6.3 Astra and Claude Fable 5.2.
In contrast, \Cref{app:group-cost,app:comb} were generated
predominantly by GPT-6.3 Astra with light editing from the authors.

    \end{abstract}

    \clearpage
    \pagenumbering{arabic}
    \section{Introduction}\label{sec:introduction}
    In the Steiner tree problem we are given a connected undirected graph $G = (V, E)$ with positive edge costs $c(e)$
and a set $R \subseteq V$ of \emph{terminals}.
We seek a minimum-cost tree that spans all of the terminals $R$.
Steiner tree is one of the earliest problems known to be NP-hard
and is part of Karp's set of $21$ NP-complete problems~\cite{Kar72}.
It was later shown by Chleb{\'{\i}}k and Chleb{\'{\i}}kov{\'{a}} that
Steiner tree is NP-hard to approximate within a factor of $96/95$~\cite{CC08}.

There has been extensive research studying approximation algorithms for Steiner tree
using both combinatorial~\cite{KMB81,Zel93,KZ97,PS00,RZ05,TZ22}
and linear programming methods~\cite{AKR95,GW95a,Jai01,CKP13,BGRS13,GORZ12,BGT24,PT27}.
The linear programming line of work culminated
in an algorithm by Byrka, Grandoni, Rothvo{\ss}, and Sanit\`a,
which achieves a $\ln 4 + \eps$ approximation for every $\eps > 0$~\cite{BGRS13}.
The algorithm proceeds by iteratively sampling a directed component from a linear programming relaxation,
contracting the component, and solving the relaxation again.
Recently, Traub and Zenklusen~\cite{TZ22} obtained the same approximation factor of $\ln 4 + \eps$
through a combinatorial local search algorithm.

\subsection{Our result}\label{sec:result}
In this paper, we give a deterministic $1.288$-approximation algorithm,
improving on the previous guarantee of $\ln 4 + \eps \approx 1.386$.

\begin{theorem}
    \label{thm:main}
    There is a deterministic polynomial-time
    $1.288$-approximation algorithm for Steiner tree.
\end{theorem}

Without loss of generality, we replace $G$ by its metric closure.
Let $M$ be a minimum spanning tree of the subgraph $G[R]$ induced by the terminals.
We call $M$ a \emph{terminal MST}.
It is well-known that any terminal MST yields a $2$-approximation for Steiner tree.
Let $c_{\min}$ and $c_{\max}$ be the smallest and largest edge costs in $M$,
respectively\footnote{We show in \Cref{lem:mst-thresholds} that these quantities are independent of the choice of $M$.}.
A key parameter in our algorithm is the ratio $\rho = c_{\max}/c_{\min}$.

We first observe that to achieve an $\alpha + \eps$ approximation for Steiner tree,
it suffices to achieve an $\alpha + \eta$ approximation on instances where $\rho$ is bounded by a constant.
To the best of our knowledge, this is a novel reduction
that we hope will prove useful in obtaining further improvements for Steiner tree.

\begin{restatable}{lemma}{reductionlemma}
    \label{lem:reduction}
    Let $\alpha \ge 1$.
    Suppose that for every fixed $\rho_0 \ge 1$ and $\eta > 0$ there is a deterministic polynomial-time
    $(\alpha + \eta)$-approximation algorithm for instances with $\rho \le \rho_0$.
    Then for every fixed $\epsilon > 0$ there is a deterministic polynomial-time
    $(\alpha + \epsilon)$-approximation algorithm for Steiner tree.
\end{restatable}

We next give our randomized approximation algorithm whose
running time is polynomial assuming that $\rho$ is bounded.
We will later show how this algorithm can be derandomized.

A key ingredient in our algorithm is the following linear programming relaxation for Steiner tree.
Fix an arbitrary terminal $r$ as the \emph{root} and write $U = R \setminus \{r\}$
for the set of all non-root terminals.
Let $\ell$ be a constant (depending on $\rho$ and $\eta$) and
consider the set $\mathcal J$ of all nonempty subsets of $U$ of size at most $2\ell - 2$.
For each $J \in \mathcal J$, let $c_J$ denote the cost of an optimal Steiner tree in $G$ spanning $J \cup \{r\}$.
Since $\ell$ is constant, we can compute $c_J$ in polynomial time.

Introduce an LP variable $x_J \in [0, 1]$ for each $J \in \mathcal J$.
Our LP minimizes the sum of $x_J \cdot c_J$ subject to the constraint that for every terminal $v \in U$,
the sum of $x_J$ for groups $J$ containing $v$ is exactly $1$.
Note that in an integer solution where $x_J \in \{0, 1\}$,
the solution produces an exact partition of the terminals $U$, induced by the groups $J$ with $x_J = 1$.
Since the trees corresponding to each group contain $r$, their union contains a Steiner tree spanning $R$
of cost at most the LP cost $\sum_J x_J c_J$.
Furthermore, we show that for our choice of $\ell$,
the optimal solution satisfies $\sum_J x_J c_J \le (1 + \eta)\opt$.

Our randomized algorithm solves the above LP relaxation once
and then directly produces a Steiner tree.
Assign each group $J$ of positive weight an independent exponential clock of rate $x_J$
and process the groups in the order in which their clocks ring.
When processing a group $J$, we connect its previously unprocessed terminals to $r$
or to previously processed terminals in $J$ at minimum cost.
After processing all groups, the union of these connections contains a tree spanning all terminals in $R$.
Finally, we show that the expected total cost of these connections is at most $1.288$ times the LP optimum.
We remark that since we compare against the LP optimum,
our analysis also shows that the integrality gap of our LP relaxation for Steiner tree is at most $1.288$.

In the main body of the paper, we present a simpler analysis of the same algorithm,
which yields an approximation factor of $1 + 1/e + \eta \approx 1.368$.
In \Cref{app:group-cost}, we present a tighter analysis,
which proves the $1.288$ approximation factor\footnote{
    The current best analysis from GPT 6.3 Astra yields an approximation factor of $1.27913 + \eps$.
    However, this analysis is substantially more complicated
    than the one presented in \Cref{app:group-cost} and requires
    computer verification of a large collection of inequalities.
}.

\begin{restatable}{lemma}{boundedlemma}
    \label{lem:bounded}
    For $\eta > 0$, there is a deterministic $(1.287488 + \eta)$-approximation algorithm for Steiner tree.
    For fixed $\rho$ and $\eta$, the algorithm runs in polynomial time.
\end{restatable}

Combining~\Cref{lem:reduction,lem:bounded} gives the $1.288$ approximation algorithm for Steiner tree.

\paragraph{Concurrent Work.}
We have come to know of concurrent and independent work by Hajiaghayi and Hajiaghayi~\cite{HH27} that presents a $(\ln 4 - 3 \cdot 10^{-6})$-approximation algorithm for Steiner tree.
In contrast to our LP-based algorithm,
their algorithm is based on the local search framework of Traub and Zenklusen.

\paragraph{Organization.}
We prove~\Cref{lem:reduction} in~\Cref{sec:scales}.
(We note that the subsequent sections only require the statement of~\Cref{lem:reduction},
so they can be read before reading \Cref{sec:scales}.)
In \Cref{sec:groups}, we introduce our linear programming relaxation
and corresponding randomized algorithm for instances with bounded $\rho$.
In \Cref{sec:guarantee} we analyze the randomized algorithm
and show that it achieves an approximation factor of $1 + 1/e + \eta$ in expectation.
In \Cref{sec:derandomization},
we derandomize the algorithm to give a deterministic algorithm that achieves the same approximation factor
as the randomized algorithm.
In \Cref{app:group-cost}, we present a tighter analysis of the same algorithm,
showing an approximation factor of $1.288$.
Finally, in \Cref{app:comb}, we show a lower bound of $607/480 \approx 1.264$
for the approximation factor of our algorithm.

    \section{Preliminaries}\label{sec:prelim}
    Let $G=(V,E)$ be a connected undirected graph with positive rational edge costs $c(e)$,
and let $R\subseteq V$ be the set of \emph{terminals}.
We write $n=|V|$ and $k=|R|$.
A \emph{Steiner tree} for $R$ is a tree in $G$ spanning $R$.
Its vertices outside $R$ are called \emph{Steiner vertices}.
For a subgraph $F$ of $G$, let $c(F)=\sum_{e\in E(F)}c(e)$.
We write $\opt$ for the minimum cost of a Steiner tree for $R$.
For vertices $u,v$ of a connected graph $H$, let $d_H(u,v)$ be the cost of a
shortest $u$--$v$ path in $H$. The \emph{metric closure} of $H$ is the complete graph
on $V(H)$ in which each edge $uv$ has cost $d_H(u,v)$.

We assume without loss of generality that $G$ has been
replaced by its metric closure.
Let $G[R]$ be the subgraph of $G$ induced by the terminals.
A \emph{terminal MST} is a minimum spanning tree (MST) of $G[R]$.
It is well-known that any terminal MST gives a $2$-approximation
for Steiner tree (see, e.g.,~\cite[Theorem~3.3]{Vaz10}).

\begin{observation}\label{obs:terminal-mst}
    Every terminal MST $M$ satisfies $c(M)\le 2\opt$.
\end{observation}

Throughout the paper, we arbitrarily fix $M$ to be any terminal MST of $G$.
Let
\[
    c_{\min}=\min_{e\in E(M)} c(e), \qquad
    c_{\max}=\max_{e\in E(M)} c(e), \qquad
    \rho=\frac{c_{\max}}{c_{\min}}.
\]

\begin{lemma}\label{lem:mst-thresholds}
    The values of $c_{\min}$ and $c_{\max}$ are independent of the choice of $M$.
\end{lemma}
\begin{proof}
    Let $M'$ be another terminal MST. For any edge $uv$ of $M$, the $u$--$v$ path in $M'$
    contains an edge $e$ joining the two components of $M-uv$.
    Since $M-uv+e$ and $M'-e+uv$ are both spanning trees, optimality of $M$ and $M'$
    implies $c(uv)=c(e)$. Thus every edge cost in $M$ occurs in $M'$ and vice versa.
\end{proof}

When designing the algorithm, it will be convenient to cap every edge cost in $G$ at $c_{\max}$.
We show that doing so preserves the value of $\opt$ and that $M$ remains a terminal MST.

\begin{lemma}\label{lem:cost-cap}
    Replacing each edge cost $c(e)$ by $\min\{c(e),c_{\max}\}$ preserves
    $\opt$, the optimality of $M$, and $\rho$.
    Given a Steiner tree for $R$ under the new costs, we can find in polynomial
    time a Steiner tree for $R$ of no greater cost under the original costs.
\end{lemma}
\begin{proof}
    Consider a Steiner tree $T$ under the new edge costs,
    and let $b$ be the number of edges in $T$ whose costs decreased.
    Deleting those $b$ edges results in at most $b+1$ components that contain terminals.
    Since $M$ spans $R$, we can reconnect the components containing terminals using
    at most $b$ edges of $M$, each of original cost at most $c_{\max}$.
    This costs at most what we paid for the deleted edges under the new costs.
    Thus $\opt$ cannot decrease, and it cannot increase since no edge cost increases.

    Suppose a spanning tree $M'$ of $G[R]$ were cheaper than $M$ under the new costs.
    Applying the construction above to $M'$ gives a spanning tree of $G[R]$
    whose cost under the original edge costs is at most that of $M'$ under the new edge costs.
    This contradicts the optimality of $M$.
    Hence $M$ remains a terminal MST and $\rho$ is unchanged.
\end{proof}

Thus, we assume throughout that every edge of $G$ costs at most $c_{\max}$.

    \section[Reduction to a bounded ratio of terminal MST edge costs]{Reduction to a bounded ratio of MST edge costs}
    \label{sec:scales}In this section, we prove \Cref{lem:reduction}.

\reductionlemma*

At a high level, we prove \Cref{lem:reduction} by decomposing the original Steiner tree
instance into a collection of subproblems, each of which
is a Steiner tree instance with bounded ratio $\rho$.
We will then show that taking the union of Steiner trees from the subproblems
gives a Steiner tree for the original instance,
and that the sum of the optimal costs of all the subproblems is essentially $(1 + \eps)\opt$.
This would imply that computing an $\alpha$ approximation for each subproblem
and then taking the union of those solutions yields an $\alpha + \eps$
approximation for the original instance.

\subsection{Decomposing the instance}\label{sec:scale-instances}

We now describe how to construct the collection of subproblems.
Consider the terminal MST $M$, and a \emph{threshold} $z > 0$.
Let $M_{\le z}$ be the subgraph of $M$ consisting of all edges with cost at most $z$.
The connected components of $M_{\le z}$ partition the terminals $R$,
and we call each such component a \emph{$z$-cluster}.

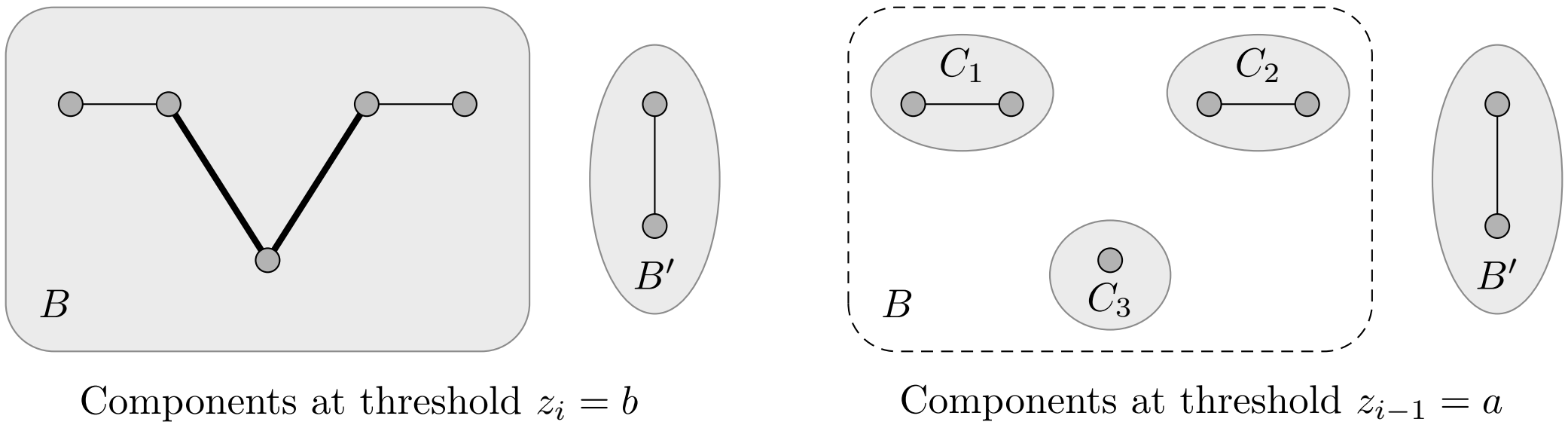
\begin{figure}[ht]
    \centering
    \begin{tikzpicture}[
        term/.style={circle, draw, fill=black!30, inner sep=0pt, minimum size=6pt},
        blob/.style={fill=black!8, draw=black!45},
        lab/.style={font=\small, inner sep=1.5pt}]
        \foreach \panel/\offset in {0/0,1/7.4} {
            \begin{scope}[xshift=\offset cm]
                \ifnum
                    \panel=0
                    \path[blob, rounded corners=12pt] (0,-0.32) rectangle (4.6,2.7);
                    \draw[line width=1.6pt] (1.43,1.85) -- (2.3,0.48) -- (3.17,1.85);
                    \node[lab] at (3.1,-0.78) {Components at threshold $z_i=b$};
                \else
                    \draw[densely dashed, rounded corners=12pt] (0,-0.32) rectangle (4.6,2.7);
                    \path[blob] (1,1.95) ellipse [x radius=0.80, y radius=0.51];
                    \path[blob] (3.6,1.95) ellipse [x radius=0.80, y radius=0.51];
                    \path[blob] (2.3,0.35) ellipse [x radius=0.53, y radius=0.48];
                    \node[lab] at (1,2.19) {$C_1$};
                    \node[lab] at (3.6,2.19) {$C_2$};
                    \node[lab] at (2.3,0.13) {$C_3$};
                    \node[lab] at (3.1,-0.78) {Components at threshold $z_{i-1}=a$};
                \fi
                \node[lab] at (0.43,0.1) {$B$};
                \path[blob] (5.7,1.19) ellipse [x radius=0.57, y radius=1.18];
                \node[lab] at (5.7,0.36) {$B'$};
                \draw (0.57,1.85) -- (1.43,1.85);
                \draw (3.17,1.85) -- (4.03,1.85);
                \draw (5.7,1.85) -- (5.7,0.78);
                \foreach \x in {0.57,1.43,3.17,4.03,5.7}
                \node[term] at (\x,1.85) {};
                \node[term] at (2.3,0.48) {};
                \node[term] at (5.7,0.78) {};
            \end{scope}
        }
    \end{tikzpicture}
    \caption[Refinement of the terminal partition at consecutive thresholds.]
    {Lowering the threshold from $b$ to $a$ removes the two thick edges of $M$.
    The cluster $B$ splits into $C_1,C_2,C_3$, while $B'$ remains unchanged.
    The dashed outline on the right shows the original cluster $B$.}
    \label{fig:scale-refinement}
\end{figure}

We choose an increasing sequence of thresholds $(z_j)_{j\in\mathbb Z}$ and
construct subproblems for each pair of consecutive thresholds $a=z_{i-1}$ and $b=z_i$.
As illustrated in~\Cref{fig:scale-refinement},
the partition into $a$-clusters is a refinement of the partition into $b$-clusters,
i.e., each $a$-cluster is exactly contained in some $b$-cluster.

Now suppose we have connected the terminals within each $a$-cluster.
For a $b$-cluster $B$, let $C_1$,\dots,$C_m$ be the $a$-clusters that partition $B$.
If $m=1$, the terminals in $B$ are already connected.
If $m\ge 2$, we create one subproblem to connect $C_1,\ldots,C_m$ to one another.

To form this subproblem, we take a fresh copy of $G$, contract each $C_j$ to a
vertex $v_j$, and take the metric closure of the resulting graph.
We declare the terminal set to be $\{v_1,\ldots,v_m\}$.
All other vertices, including the original terminals outside $B$, are available as Steiner vertices.
In~\Cref{fig:scale-refinement}, the interval $(a,b]$ gives just one subproblem,
with three terminals corresponding to $C_1,C_2,C_3$.

It remains to choose the thresholds.
Fix an integer $w\ge 1$.
For each \emph{shift} $s\in\{0,\ldots,w-1\}$, we set $z_j=2^{s+wj}$ for all $j\in\mathbb Z$.
Let $\mathcal I_s$ be the collection of subproblems constructed for this shift over all
intervals $(z_{i-1},z_i]$.
The ratio $z_i/z_{i-1}=2^w$ bounds $\rho$ in every subproblem, as we show next.
We will later show that for every $w$, there exists some shift $s$
where the sum of optimal costs to the subproblems in $\mathcal I_s$
is at most $(1 + 4/w)\opt$.

\begin{lemma}\label{lem:scale-instances}
    Fix a shift $s$. In a subproblem for $(a,b]$, every edge of a terminal MST has cost in $(a,b]$, so $\rho\le 2^w$.
    Given a solution to each subproblem in $\mathcal I_s$, we can construct a Steiner tree for $R$
    of cost at most the sum of their costs.
\end{lemma}
\begin{proof}
    Consider the subproblem for a $b$-cluster $B$ as above.
    Contracting $C_1,\ldots,C_m$ in the tree $M[B]$ leaves a tree on $v_1,\ldots,v_m$
    consisting of $m-1$ edges of cost in $(a,b]$.
    Taking the metric closure can only decrease the costs of the edges of this tree,
    so Kruskal's algorithm connects all $m$ terminals using edges of cost at most $b$.

    To see why every edge of the terminal MST costs more than $a$, recall that
    Kruskal's algorithm on $G[R]$ gives precisely the $a$-clusters after processing
    all edges of cost at most $a$. Thus terminals in distinct $a$-clusters are at
    distance greater than $a$ in $G$. Now consider a shortest path between two distinct
    terminals in the contracted graph. The segment between the first two contracted
    vertices it visits corresponds to a path in $G$ between distinct $a$-clusters
    and hence costs more than $a$.

    Finally, process the intervals in increasing order of cost.
    Expand the edges of each solution into paths in the contracted graph and restore
    the original endpoints of their edges in $G$. Edges incident to $v_j$ may now
    have different endpoints in $C_j$. By induction, the earlier solutions already
    connect all terminals within each $C_j$, so adding the solution for $B$ connects
    all terminals in $B$. Eventually the only cluster is $R$, so the union contains
    a Steiner tree of cost at most the sum of the solution costs.
\end{proof}

\subsection[The cost of a single shift]{The cost of a single shift}
\label{sec:scale-cost}

Let $\opt_s=\sum_{I\in\mathcal I_s}\opt(I)$ be the sum of the optimum costs of the subproblems for shift $s$.
We would like for $\opt_s = \opt$.
However, splitting an optimum tree among the subproblems may require paying
for the same edge several times.
The following lemma bounds the extra cost on average.

\begin{lemma}\label{lem:scale-average}
    For every integer $w\ge 1$,
    \[
        \frac{1}{w}\sum_{s=0}^{w-1}\opt_s \le \left(1+\frac{4}{w}\right)\opt.
    \]
\end{lemma}

We first show how the above lemma implies~\Cref{lem:reduction}.
The remainder of the section will then be dedicated to proving the lemma.

\begin{proof}[Proof of~\Cref{lem:reduction} assuming \Cref{lem:scale-average}]
    Fix $\epsilon>0$. Choose $\eta>0$ small enough and then an integer $w$ large enough
    that $(\alpha+\eta)(1+4/w)\le\alpha+\epsilon$.
    By~\Cref{lem:scale-average}, there exists some shift $s$ satisfying $\opt_s\le(1+4/w)\opt$.

    For each shift $s \in \{0, \dots, w - 1\}$, run the assumed algorithm with $\rho_0=2^w$ and accuracy $\eta$
    on every subproblem and combine the solutions using~\Cref{lem:scale-instances}.
    Each shift $s$ results in a Steiner tree spanning $R$ of cost at most $(\alpha+\eta)\opt_s$.
    Return the cheapest of the $w$ resulting trees.
    Its cost is at most
    \[
        (\alpha+\eta)\min_s\opt_s
        \le (\alpha+\eta)\left(1+\frac{4}{w}\right)\opt
        \le (\alpha+\epsilon)\opt.
    \]

    To see that this procedure runs in polynomial time,
    note that we only need to consider the intervals $(z_{i-1}, z_i]$
    that contain the cost of an edge of $M$.
    To identify these intervals, we compute for each edge $e$ of $M$ the smallest $i$
    such that $c(e)\le z_i$.
    Each subproblem merges at least two clusters, so there are at most $|R|-1$
    subproblems per shift.
    Constructing each subproblem and combining the solutions take polynomial time.
    Since $w$, $\rho_0$ and $\eta$ are constants for fixed $\alpha$ and $\epsilon$,
    the running time is polynomial.
\end{proof}

We prove~\Cref{lem:scale-average} by first bounding $\opt_s$ for a fixed shift $s$.
Fix an optimal Steiner tree $T$ spanning $R$, so $c(T) = \opt$.
Write $d_G$ and $d_T$ for distances in $G$ and $T$, respectively.
Since $T$ is a subgraph of $G$, we have $d_G \le d_T$ on $R$.
Let $Q$ be a terminal MST for distances in $T$, that is, a minimum spanning tree of the complete graph on $R$
in which each edge $uv$ has cost $d_T(u,v)$.
Thus each edge $uv$ of $Q$ represents the unique path from $u$ to $v$ in $T$.
We use the same $T$ and $Q$ for every shift.

For a shift $s$, the \emph{rounded cost} of an edge of $Q$ is the lower endpoint
of the interval containing its length.
For consecutive thresholds $a<b$ of this shift, write
\[
    \widehat c_s(uv)=a \quad\text{if } a<d_T(u,v)\le b,
    \qquad
    \widehat c_s(Q)=\sum_{uv\in E(Q)}\widehat c_s(uv).
\]

\begin{lemma}
    \label{lem:scale-charge}
    For every shift $s$, we have
        \[
            \opt_s\le \opt+\widehat c_s(Q).
        \]
\end{lemma}
\begin{proof}
    Fix a shift $s$.
    Ideally, for each interval $(a,b]$ we would use the edges $uv$ of $Q$
    with $a<d_T(u,v)\le b$, expanding each into its path in $T$.
    The cost in excess of $c(T)$ comes from using parts of these paths in more than one subproblem.

    There is one obstruction to using $Q$ alone.
    Since $d_G$ can be smaller than $d_T$, the edges of $Q$ of length at most $b$ need not connect
    all the terminals of a $b$-cluster. See~\Cref{fig:obstruction}.
    We show that we can replace some edges of $Q$ by edges of $M$
    and pay for the latter in full with the rounded costs of the edges they replace.

    \begin{figure}[ht]
        \centering
        \begin{tikzpicture}[
            term/.style={circle, draw, fill=black!30, inner sep=0pt, minimum size=6pt},
            stein/.style={circle, draw, fill=white, inner sep=0pt, minimum size=4.5pt},
            cost/.style={fill=white, inner sep=1.5pt, font=\small},
            cluster/.style={rounded corners=9pt, densely dashed, draw=black!55}]
            \begin{scope}
                \draw[black!55] (-1.1,0.9) .. controls (0.2,1.7) and (1.2,1.0) .. node[cost, pos=0.5] {$4$} (1.6,0);
                \draw[very thick] (0,0) -- node[cost] {$2$} (-1.1,0.9);
                \draw[very thick] (0,0) -- node[cost] {$2$} (-1.1,-0.9);
                \draw[very thick] (0,0) -- node[cost] {$3$} (1.6,0);
                \node[term, label=left:$A$] at (-1.1,0.9) {};
                \node[term, label=left:$B$] at (-1.1,-0.9) {};
                \node[term, label=right:$C$] at (1.6,0) {};
                \node[stein, label=below:$v$] at (0,0) {};
                \node at (0.2,-2.0) {(a) $G$, with $T$ in bold};
            \end{scope}
            \begin{scope}[xshift=5.0cm]
                \draw[cluster] (-1.75,-1.45) rectangle (2.25,1.45);
                \draw[thick] (-1.1,0.9) -- node[cost] {$4$} (-1.1,-0.9);
                \draw[thick] (-1.1,0.9) -- node[cost] {$4$} (1.6,0);
                \node[term, label=left:$A$] at (-1.1,0.9) {};
                \node[term, label=left:$B$] at (-1.1,-0.9) {};
                \node[term, label=right:$C$] at (1.6,0) {};
                \node at (0.2,-2.0) {(b) $M$: one $4$-cluster};
            \end{scope}
            \begin{scope}[xshift=10.0cm]
                \draw[cluster] (-1.75,-1.45) rectangle (-0.7,1.45);
                \draw[cluster] (1.15,-0.5) rectangle (2.25,0.5);
                \draw[thick] (-1.1,0.9) -- node[cost] {$4$} (-1.1,-0.9);
                \draw[thick, dashed] (-1.1,0.9) -- node[cost] {$5$} (1.6,0);
                \node[term, label=left:$A$] at (-1.1,0.9) {};
                \node[term, label=left:$B$] at (-1.1,-0.9) {};
                \node[term, label=right:$C$] at (1.6,0) {};
                \node at (0.2,-2.0) {(c) $Q$: edges of length at most $4$};
            \end{scope}
        \end{tikzpicture}
        \caption[The two terminal MSTs for one cluster.]
        {An example with $w = 2$ and $s = 0$, so that $1$, $4$ and $16$ are thresholds.
            (a) The graph $G$ and an optimum tree $T$.
            (b) The terminal MST $M$ for distances in $G$: both edges cost $4$, so $\{A, B, C\}$
            is one $4$-cluster.
            (c) The terminal MST $Q$ for distances in $T$: its edge $AC$ has length $5$,
            so its edges of length at most $4$ leave $C$ out.
        In the proof of~\Cref{lem:scale-charge}, Kruskal's algorithm takes $AB$ from $Q$
            at rounded cost $1$
            and then $AC$ from $M$ at cost $4$, ahead of the edge $AC$ of $Q$,
            whose rounded cost is also $4$.}
        \label{fig:obstruction}
    \end{figure}
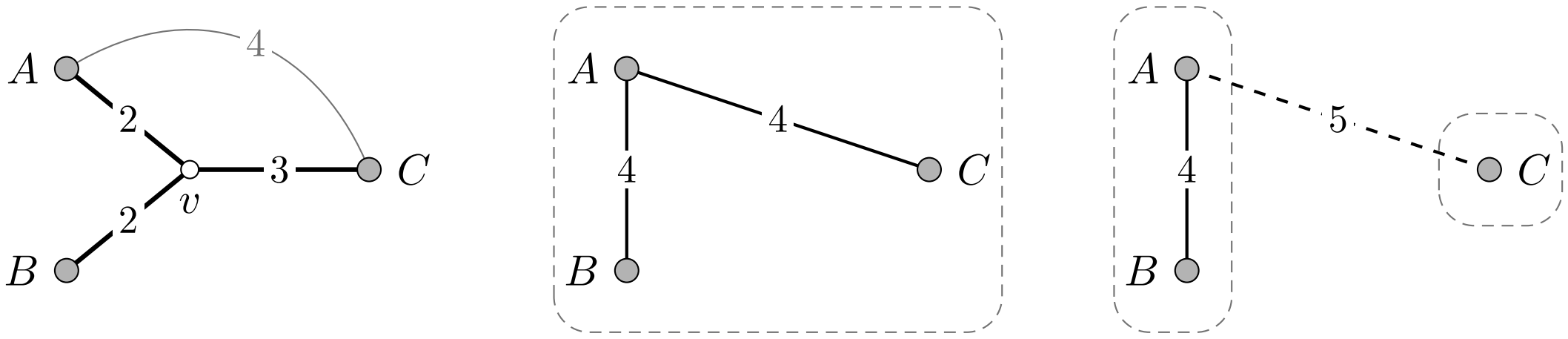

    Form a multigraph on $R$ from the edges of $M$ and $Q$, keeping both copies of any common
    edge.
    Give each edge of $M$ its cost in $G$ and each edge of $Q$
    its rounded cost.
    Run Kruskal's algorithm with these costs, taking edges of $M$ first in case of ties.
    Let $F$ be the resulting tree and $p(F)$ its cost.
    Since $Q$ is a spanning tree of the multigraph,
    \[
        p(F) \le \widehat c_s(Q).
    \]

    Say that an edge $uv$ \emph{belongs to} the interval $(a,b]$ between consecutive thresholds
    if it is an edge of $Q$ with $a < d_T(u,v) \le b$
    or an edge of $M$ with $a < d_G(u,v) \le b$.
    For Kruskal's algorithm, the edges of $Q$ in this interval all cost exactly $a$,
    and the edges of $M$ have costs in $(a,b]$.
    Hence the algorithm goes through the intervals in increasing order,
    and within each interval it processes the edges of $Q$ before the edges of $M$.
    Ties between intervals occur only at a threshold. An edge of $M$ of cost exactly $a$ belongs
    to the previous interval, and the tie breaking places it before the edges of $Q$
    of rounded cost~$a$.

    We claim that when the algorithm finishes the interval $(a,b]$,
    the components of its forest are exactly the $b$-clusters.
    Every $b$-cluster is connected, because the algorithm has processed every edge of $M$
    of cost at most $b$.
    No two different $b$-clusters have been merged, because every edge $uv$ processed so far
    is an edge of $M$ of cost at most $b$ or an edge of $Q$
    with $d_G(u,v) \le d_T(u,v) \le b$.

    The components were the $a$-clusters when the previous interval ended.
    Consequently, within each $b$-cluster $B$, the edges selected during $(a,b]$ connect
    the $a$-clusters after contraction.
    In the subproblem for $B$,
    take each such edge from $M$
    and expand each such edge from $Q$ into its path in $T$.
    The union of the edges and paths spans the terminals of the
    subproblem after contraction, so it suffices to bound the total cost
    of these unions over all subproblems.

    Fix an edge $uv$ of $Q$ with $a < d_T(u,v) \le b$,
    which we use in a subproblem for $(a,b]$, and
    view its path in $T$ as an interval of length $d_T(u,v)$.
    The \emph{end segments} of the path are its first and last stretches of length $a/2$,
    and its \emph{middle} is the rest.
    The cost $p(F)$ pays for the edges from $M$ in full and for the two end segments of each path from $Q$.
    It remains to pay for the middle of each path from $Q$.

    We claim that no path in $T$ of length at most $a$ between two terminals meets the middle. See~\Cref{fig:end-segments}.
    Indeed, suppose such a path contains a point $x$ of the middle.
    One of its ends is a terminal $r$ with $d_T(x,r) \le a/2$, while $d_T(x,u)$ and $d_T(x,v)$ both exceed $a/2$,
    so
    \[
        d_T(u,r) \le d_T(u,x) + d_T(x,r) < d_T(u,x) + d_T(x,v) = d_T(u,v)
    \]
    and likewise $d_T(v,r) < d_T(u,v)$.
    Then $uv$ is strictly the longest edge of the triangle on $u$, $v$, $r$, so it cannot belong to the MST $Q$.

    \begin{figure}[ht]
        \centering
        \begin{tikzpicture}[
            term/.style={circle, draw, fill=black!30, inner sep=0pt, minimum size=6pt},
            stein/.style={circle, draw, fill=white, inner sep=0pt, minimum size=4.5pt}]
            \draw[thick] (2.5,0) -- (7.5,0);
            \draw[line width=2.4pt, black!70] (0,0) -- (2.5,0);
            \draw[line width=2.4pt, black!70] (7.5,0) -- (10,0);
            \draw[thick, dashed] (3.4,1.5) -- (4.6,0) -- (5.9,1.5);
            \node[right] at (3.86,1.0) {$\le a/2$};
            \node at (4.65,2.05) {path of length at most $a$};
            \node[term, label=left:$u$] at (0,0) {};
            \node[term, label=right:$v$] at (10,0) {};
            \node[term, label=left:$r$] at (3.4,1.5) {};
            \node[term, label=right:$r'$] at (5.9,1.5) {};
            \node[stein, label={[yshift=-1pt]below:$x$}] at (4.6,0) {};
            \draw[|-|] (0,-0.7) -- node[below, align=center] {end segment\\$a/2$} (2.5,-0.7);
            \draw[|-|] (2.5,-0.7) -- node[below] {middle} (7.5,-0.7);
            \draw[|-|] (7.5,-0.7) -- node[below, align=center] {end segment\\$a/2$} (10,-0.7);
        \end{tikzpicture}
        \caption[End segments of a path in the tree.]
        {The path in $T$ of an edge $uv$ of $Q$ with $a < d_T(u,v) \le b$.
        A path of length at most $a$ between terminals $r$ and $r'$ cannot meet the middle at a point $x$ as drawn:
        its nearer end $r$ would be closer to both $u$ and $v$ than they are to each other.}
        \label{fig:end-segments}
    \end{figure}
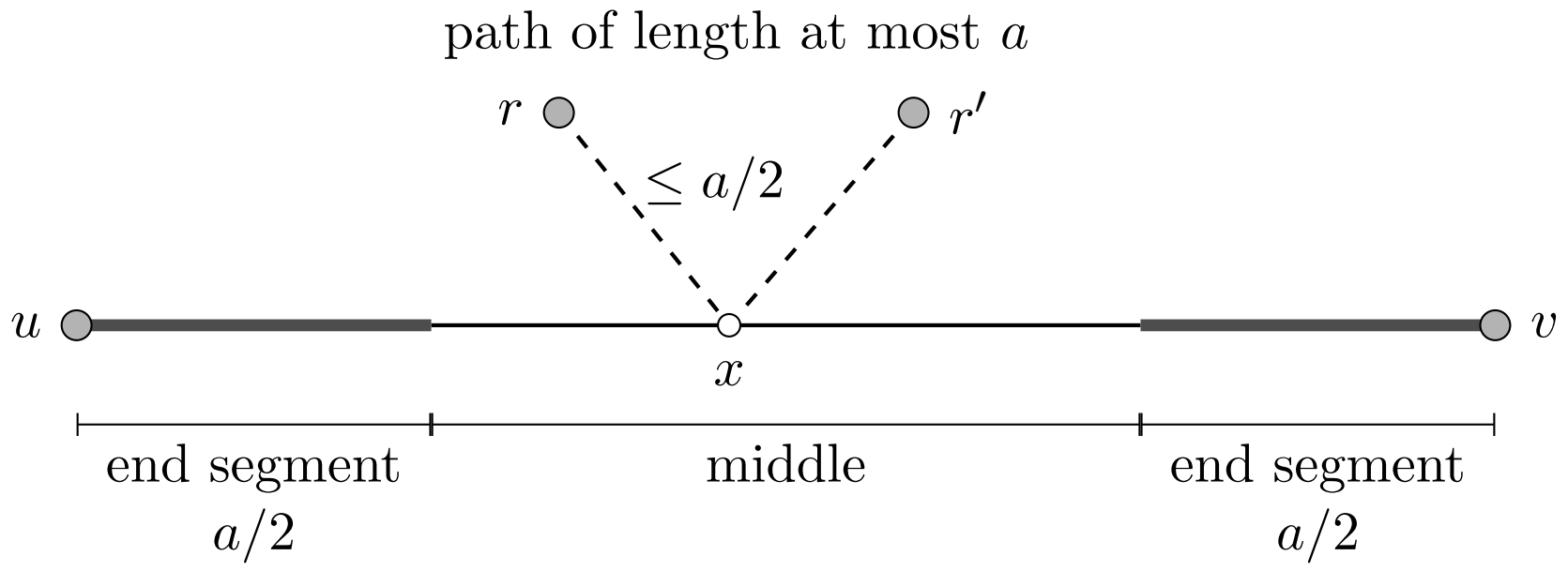

    As shown above, the middle of a path meets no path from $Q$ used in an earlier interval.
    If two paths from $Q$ in the same interval $(a,b]$ meet at $x$, each has an end within distance $b/2$ of $x$.
    These two ends are at distance at most $b$ in $G$, so the paths belong to the same subproblem,
    where we take their union.
    Thus the middles used in different subproblems are disjoint parts of $T$.
    They cost at most $c(T)$ in total, giving the bound
    $\opt_s \le c(T)+p(F)\le \opt+\widehat c_s(Q)$.
\end{proof}

\subsection[Averaging over shifts]{Averaging over shifts}

\begin{proof}[Proof of~\Cref{lem:scale-average}]
    By~\Cref{lem:scale-charge}, it suffices to show that
    $\sum_{s=0}^{w-1}\widehat c_s(Q)\le 4\opt$.
    For each edge $uv$ of $Q$, the $w$ rounded costs $\widehat c_s(uv)$ are distinct powers of two
    strictly below $d_T(u,v)$, since their exponents are distinct modulo $w$.
    Hence
    \[
        \sum_{s=0}^{w-1}\widehat c_s(uv)
        < d_T(u,v)\Bigl(1+\frac12+\frac14+\dotsb\Bigr)=2d_T(u,v).
    \]

    Doubling the edges of $T$ and shortcutting an Euler tour in the metric of $T$
    gives a tour of $R$ of cost at most $2c(T)=2\opt$.
    Since $Q$ is a terminal MST in this metric, summing over its edges gives
    \[
        \sum_{s=0}^{w-1}\widehat c_s(Q)
        \le 2\sum_{uv\in E(Q)}d_T(u,v)
        \le 4\opt.
    \]
    Averaging~\Cref{lem:scale-charge} over all shifts now gives
    \[
        \frac{1}{w}\sum_{s=0}^{w-1}\opt_s
        \le \opt+\frac{1}{w}\sum_{s=0}^{w-1}\widehat c_s(Q)
        \le \left(1+\frac{4}{w}\right)\opt. \qedhere
    \]
\end{proof}

This completes the proof of~\Cref{lem:reduction}.

    \section{A randomized algorithm for bounded-ratio instances}\label{sec:groups}
    \label{sec:bounded-rho-alg}

In this section, we introduce our LP relaxation and corresponding randomized algorithm.
Arbitrarily fix one terminal to be the root $r \in R$, and write $U = R \setminus \{r\}$.
Recall from~\Cref{lem:cost-cap} that we may assume every edge of $G$ costs at most $c_{\max}$.
In particular, we can join any terminal directly to $r$ at cost at most $c_{\max}$.

\subsection{The linear program}\label{sec:group-lp}

Fix an accuracy parameter $0 < \eta \le 1$.
Set $\ell = \ceil{3\rho/\eta}$ and let $\mathcal J$ consist of
all nonempty subsets of $U$ with at most $2\ell - 2$ elements.
For each such \emph{group} $J \in \mathcal J$,
let $c_J$ be the minimum cost of a Steiner tree in $G$ spanning $J \cup \{r\}$.
Since $\abs{J \cup \{r\}} \le 2\ell - 1$ and $\ell$ is constant, we can compute all group costs $c_J$
in polynomial time~\cite{DW71}.

To define the LP, assign each group $J$ a variable $x_J$.
For each $B \in \mathcal J$, let
\[
    \mu(B) = \sum_{\substack{J \in \mathcal J \\ J \cap B \ne \varnothing}} x_J
    \qquad\text{and}\qquad
    \sigma(B) = \sum_{\substack{J \in \mathcal J \\ B \subseteq J}} x_J .
\]
Informally, $\mu(B)$ is the sum of LP variables whose group intersects $B$,
and $\sigma(B)$ is the sum of LP variables whose group fully contains $B$.
Consider the following linear program.
\refstepcounter{linearprogram}\label{eq:group-lp}
\begin{equation*}
    \tag{\thelinearprogram}
    \begin{aligned}[t]
        \min\quad & \sum_{J \in \mathcal J} c_J x_J \\
        \text{subject to}\quad & \sum_{J \ni i} x_J = 1 && (i \in U),\\
                               & \mu(B) + \sigma(B) \ge 2 && (B \in \mathcal J),\\
                               & x_J \ge 0 && (J \in \mathcal J).
    \end{aligned}
\end{equation*}

This LP is essentially a partition LP, which enforces that each terminal $i \in U$
is covered by variables that sum to exactly $1$.
The extra constraint $\mu(B) + \sigma(B) \ge 2$ holds for every integral partition of $U$ into groups.
If one group contains $B$, then both $\mu(B)$ and $\sigma(B)$ are $1$.
Otherwise, at least two groups intersect $B$, so $\mu(B) \ge 2$.
This additional constraint will be useful in the analysis of our algorithm.

For fixed $\ell$, there are only polynomially many groups,
so we can find an optimal solution $x$ to~\Cref{eq:group-lp} in polynomial time.
We now upper bound the optimum of~\Cref{eq:group-lp} in terms of $\opt$ by exhibiting a cheap integral solution.

\begin{lemma}
    \label{lem:tree-partition}
    Let $T$ be a tree rooted at $r$ and let $U \subseteq V(T) \setminus \{r\}$.
    Then $U$ can be partitioned into sets spanned by edge-disjoint subtrees of $T$,
    each of size between $\ell$ and $2\ell - 2$, except possibly one smaller set whose subtree contains $r$.
\end{lemma}
\begin{proof}
    Process the vertices of $T$ from the leaves up.
    Each child of a vertex $v$ passes up a subtree containing that child and a list of fewer than $\ell$
    elements of $U$ not yet assigned to sets.
    Extend each subtree with a nonempty list by its edge to $v$, and if $v \in U$, add the one-vertex subtree with list $\{v\}$.
    These subtrees contain $v$ and are edge-disjoint.
    Collect them until their lists contain at least $\ell$ elements, and set aside their union;
    the elements on its lists form a set of size between $\ell$ and $2\ell - 2$.
    Repeat while possible, and pass up the union of the remaining subtrees with their combined list.
    At the root, any remaining elements form one last set, whose subtree contains $r$.
\end{proof}

\begin{lemma}
    \label{lem:lp-bound}
    The optimum of~\Cref{eq:group-lp} is at most $(1 + 2\rho/\ell)\opt$.
\end{lemma}
\begin{proof}
    Let $T$ be an optimal Steiner tree of $G$ spanning $R$ and root $T$ at $r$.
    Applying~\Cref{lem:tree-partition} gives a partition $\mathcal P$ of $U$
    into groups whose subtrees in $T$ have a combined cost of at most $\opt$.
    At most $|U|/\ell$ of these subtrees do not contain $r$.
    Joining one terminal of each such subtree to $r$ at cost at most $c_{\max}$ gives
    $\sum_{J \in \mathcal P} c_J \le \opt + c_{\max}|U|/\ell \le (1 + 2\rho/\ell)\opt$,
    since $c_{\max}|U| = \rho c_{\min}|U| \le \rho c(M) \le 2\rho\opt$.
    Since $\mathcal P$ is a partition of $U$, it induces a feasible integral solution
    to~\Cref{eq:group-lp} of cost $\sum_{J \in \mathcal P} c_J \le (1 + 2\rho/\ell)\opt$.
\end{proof}

    \subsection{Randomized rounding}\label{sec:potential}

Fix $x$ to be any optimal solution of~\Cref{eq:group-lp}.
Rather than rounding to an integral solution of~\Cref{eq:group-lp},
our algorithm will use $x$ to directly produce a Steiner tree.
Give each group $J$ with $x_J > 0$ an independent exponential clock of rate $x_J$,
which means its ringing time $t_J$ satisfies $\Pr[t_J > t] = e^{-x_J t}$.
We process the groups in the order in which their clocks ring.

Start with the subgraph $S$ consisting of $r$ alone.
Let $Y\subseteq U$ be the union of the groups processed so far, initially empty, and call its members \emph{marked}.
We maintain that $S$ connects every marked terminal to $r$.

When we process a group $J$, its available attachment points are $r$ and the marked members of $J$.
In a copy of $G$, contract these vertices to a single vertex $q$ and find a minimum Steiner tree
spanning $q$ and the unmarked members $J \setminus Y$.
Write $\phi_J(Y)$ for its cost.
Using the marked members of $J$ as attachment points makes this price depend only on $J \cap Y$,
which will let us compute expected prices in~\Cref{sec:derandomization}.
If all members of $J$ are already marked, we skip the group.
Adding the purchased edges to $S$, with their endpoints restored in $G$, gives every member of $J$ a path to $r$.
Finally, we mark exactly the members of $J$ at this step, even if a purchased path passes through other terminals.

\figPurchaseStep

\Cref{alg:bounded} gives the full procedure described above.

\begin{algorithm}[H]
    \caption{Randomized rounding for bounded-ratio instances}\label{alg:bounded}
    \DontPrintSemicolon
    Compute an optimal solution $x$ to~\Cref{eq:group-lp}\;
    Set $Y \gets \varnothing$ and $S \gets \{r\}$\;
    Independently sample an exponential ringing time $t_J$ of rate $x_J$ for each group $J$ with $x_J > 0$\;
    \ForEach{such group $J$ in increasing order of $t_J$}{
        \lIf{$J \subseteq Y$}{\textbf{continue}}
        In a copy of $G$, contract the vertices of $(J \cap Y) \cup \{r\}$ to a single vertex $q$\;
        Find a minimum Steiner tree spanning $\{q\} \cup (J \setminus Y)$ in this copy of $G$\;
        Add its edges to $S$ with their endpoints restored in $G$, and set $Y \gets Y \cup J$\;
    }
    Return a subtree of $S$ spanning $R$\;
\end{algorithm}

The groups containing each terminal $u \in U$ have total weight one, so at least one of them has a clock.
The first such clock to ring marks $u$ and connects it to $r$. Thus the final subgraph spans $R$.
We charge each purchase its full cost $\phi_J(Y)$, even if an earlier purchase used some of the same edges.
The cost of the returned tree is at most the sum of these charges.

    \section{The expected total purchase cost}\label{sec:guarantee}
    Let $\alg$ be the total cost of~\Cref{alg:bounded}, counting each purchase in full.
In this section, we will prove that $\EE[\alg] \le (1 + 1/e + \eta)\opt$.
When the clock of a group $J$ rings, we define the \emph{charge} to $J$ to be $\phi_J(Y)$,
where $Y$ is the set of terminals marked immediately before the ring.
Groups of weight zero and groups whose members are all marked when they ring incur no charge.
By linearity of expectation,
\[
    \EE[\alg] = \sum_{J \in \mathcal J} \EE[\text{charge to } J].
\]

Fix a group $J$ with $x_J > 0$.
For any time $t \ge 0$, let $Y_t$ be the set of terminals the algorithm has marked by time $t$.
Write $P(t) = \EE_{Y_t}[\phi_J(Y_t)]$ for the expected price of connecting the unmarked members of $J$ at that time.

\begin{proposition}
    \label{prop:group-charge}
    The expected charge to $J$ satisfies
    \begin{equation}
        \label{eq:group-charge}
        \EE[\text{charge to } J] = x_J \int_0^\infty P(t)\,dt.
    \end{equation}
\end{proposition}

\begin{proof}
Write $t_J$ for the ringing time of $J$, and let $\omega$ denote the ringing times
of all positive-weight groups other than $J$.
We first hold $\omega$ fixed.
Let $q(t)$ be the price of connecting $J$ given only the marks made by the other groups by time $t$.

We compute the expected price at a fixed time $t$.
If $t_J > t$, the marks at time $t$ are exactly those made by the other groups,
so $\phi_J(Y_t) = q(t)$.
If $t_J \leq t$, every member of $J$ is marked, so $\phi_J(Y_t) = 0$.
Since $t_J$ is independent of $\omega$ and $\Pr[t_J > t] = e^{-x_J t}$, we obtain
\[
    \EE[\phi_J(Y_t) \mid \omega] = e^{-x_J t} q(t) + (1 - e^{-x_J t}) \cdot 0 = e^{-x_J t} q(t).
\]
We now compute the expected charge. At the moment $J$ rings,
the marks present are exactly those made by the other groups by time $t_J$, so the charge to $J$ is $q(t_J)$.
Since $t_J$ has density $x_J e^{-x_J t}$ and is independent of $\omega$, we have
\[
    \EE[\text{charge to } J \mid \omega] = \EE[q(t_J) \mid \omega] = \int_0^\infty x_J e^{-x_J t} q(t) \, dt
    = x_J \int_0^\infty \EE[\phi_J(Y_t) \mid \omega] \, dt.
\]
Finally, we take the expectation over $\omega$.
The integrand is nonnegative, so we may exchange the expectation with the integral,
and the law of total expectation gives
\[
    \EE[\text{charge to } J] = x_J \int_0^\infty \EE[\EE[\phi_J(Y_t) \mid \omega]] \, dt
    = x_J \int_0^\infty \EE[\phi_J(Y_t)] \, dt = x_J \int_0^\infty P(t) \, dt. \qedhere
\]
\end{proof}

For each group $J$ with $x_J > 0$, we will show that
\begin{equation}
    \label{eq:P_bound}
    \int_0^\infty P(t)\,dt \le (1 + 1/e) c_J.
\end{equation}
By~\Cref{prop:group-charge}, this bounds the expected charge to $J$ by $(1 + 1/e)x_J c_J$.
Summing over all groups gives $\EE[\alg] \le (1 + 1/e)\sum_{J \in \mathcal J} c_J x_J$.
The desired bound on $\EE[\alg]$ then follows from~\Cref{lem:lp-bound} and the choice of $\ell$.

To prove~\Cref{eq:P_bound}, we give two upper bounds on $P(t)$ in \Cref{sec:root-paths,sec:group-mst}.
We then integrate the first bound up to time one
and the second thereafter to get the desired guarantee.

\subsection{The cost of paths to the root}\label{sec:root-paths}

Fix a minimum Steiner tree $T$ in $G$ spanning $J \cup \{r\}$, of cost $c(T) = c_J$.
Prune any leaves outside $J \cup \{r\}$ and call the members of $J \cup \{r\}$ the terminals of $T$.
Both of our bounds use the following comparison between the price in $G$ and the cost of a forest in $T$.

\begin{lemma}
    \label{lem:group-forest}
    Let $Y \subseteq U$ be the marked set.
    If a forest $F \subseteq T$ connects each terminal in $J \setminus Y$ to $r$ or to a member of $J \cap Y$,
    then $\phi_J(Y) \le c(F)$.
\end{lemma}
\begin{proof}
    Contract $r$ and the terminals of $J \cap Y$ to a single vertex
    in $G$, as in~\Cref{alg:bounded}.
    The edges of $F$ connect all the unmarked members of $J$ to this vertex.
    A minimum Steiner tree spanning them and the contracted vertex therefore costs at most $c(F)$.
\end{proof}

Fix the marked set $Y$.
For each terminal $u \in J$, let $P_u$ be the unique path in $T$ from $u$ to $r$.
Taking the union of these paths over the \emph{unmarked} terminals gives the forest $F = \bigcup_{u \in J \setminus Y} P_u$.
Since this forest connects every unmarked terminal to $r$, we have by~\Cref{lem:group-forest} that $\phi_J(Y) \le c(F)$.

For each edge $e$ of $T$, let $B_e$ be the set of terminals that $e$ separates from $r$.
This set is nonempty because every leaf of $T$ is a terminal.
By construction, $F$ omits $e$ exactly when $B_e \subseteq Y$. Thus,
\[
    c(F) = c_J - \sum_{e:\,B_e \subseteq Y} c(e).
\]

Now take $Y = Y_t$ and consider the algorithm's clocks.
An edge $e$ is saved whenever a group containing all of $B_e$ rings by time $t$.
Recall that $\sigma(B_e)$ is the total LP weight of these groups.
Their clocks have total rate $\sigma(B_e)$, so we weight the edge costs by these rates and set
\[
    L = \sum_{e \in E(T)} c(e)\sigma(B_e).
\]

\begin{lemma}
    \label{lem:root-path-cost}
    For every $t \ge 0$, we have $P(t) \le c_J - (1 - e^{-t})L$.
\end{lemma}
\begin{proof}
    Fix an edge $e$ and write $\sigma = \sigma(B_e)$.
    The clocks of the groups containing all of $B_e$ have total rate $\sigma$, so one of them rings by time $t$ with probability $1 - e^{-\sigma t}$.
    On this event all of $B_e$ is marked, and the paths to $r$ omit $e$.
    Since $0 \le \sigma \le 1$, convexity of the exponential gives $e^{-\sigma t} \le \sigma e^{-t} + (1 - \sigma)$, that is, $1 - e^{-\sigma t} \ge (1 - e^{-t})\sigma$.
    Summing the expected savings of at least $(1 - e^{-t})c(e)\sigma(B_e)$ over all edges proves the bound.
\end{proof}

\subsection{Connecting to marked terminals}\label{sec:group-mst}

When $L < c_J$, the root-path bound tends to $c_J - L$ as $t$ grows.
To obtain a bound that decays to zero, we allow each unmarked terminal to connect to a marked member of $J$ or to $r$.
Consider the complete graph on $J \cup \{r\}$ in which each edge $uv$ has length $d_T(u,v)$.
For $z \ge 0$, its edges of length at most $z$ partition the terminals into connected components.
Let $\mathcal B(z)$ be the collection of their terminal sets, excluding the set containing $r$.
A component containing a mark already has an attachment point, so we count the components containing no mark.

\begin{lemma}
    \label{lem:marked-threshold}
    For every marked set $Y \subseteq U$,
    \[
        \phi_J(Y) \le \int_0^\infty \bigl|\{B \in \mathcal B(z) : B \cap Y = \varnothing\}\bigr|\,dz.
    \]
\end{lemma}
\begin{proof}
    Give every edge between two attachment points in $(J \cap Y) \cup \{r\}$ length zero, and take an MST $Q$. The right-hand side is exactly the cost of this MST $Q$ obtained by Kruskal's algorithm.

    At threshold $z$, the components that contain no attachment point are precisely the sets
    $B \in \mathcal B(z)$ containing no mark, and $Q$ has one edge longer than $z$ for each of them.
    Integrating over $z$ counts each edge for its full length, as in~\cite{BGT24}.

    Delete from $Q$ the edges between attachment points.
    Each unmarked terminal still has a path to the first attachment point on its former path to $r$.
    Expanding the remaining edges of $Q$ into paths in $T$ gives a feasible forest of at most their total length.
    The claim follows from~\Cref{lem:group-forest}.
\end{proof}

We now bound the expected number of components in~\Cref{lem:marked-threshold} at a fixed clock time $t$.
A set $B$ contains no mark precisely when no group meeting $B$ has rung.
Since these clocks are independent and have total rate $\mu(B)$, this event has probability $e^{-\mu(B)t}$.
Taking expectations in~\Cref{lem:marked-threshold} therefore gives
\[
    P(t) \;\le\; \int_0^\infty \sum_{B \in \mathcal B(z)} e^{-\mu(B)t}\,dz
    \;=\; e^{-t}\int_0^\infty \sum_{B \in \mathcal B(z)} w(B)\,dz,
    \qquad\text{where } w(B) = e^{-(\mu(B)-1)t}.
\]

\Cref{lem:charging} bounds such an integral for any weights between zero and one:
\[
    \int_0^\infty \sum_{B \in \mathcal B(z)} w(B)\,dz \;\le\; \sum_{f \in E(T)} c(f)\max\{1,\, 2w(B_f)\}.
\]
If all the weights are one, this is the familiar fact that a minimum spanning tree on $J \cup \{r\}$ costs at most $2c_J$.
In general, an edge $f$ is counted more than once only if the single set $B_f$ has weight more than $1/2$.

\Cref{lem:no-mark-probability} supplies the two facts about our weights that this requires.
For $t \ge 1$, every weight is at most one, and $2w(B_f) \le 1 + \sigma(B_f)$; the latter is where the LP constraint $\mu(B_f) + \sigma(B_f) \ge 2$ enters.
Each edge is therefore counted at most $1 + \sigma(B_f)$ times, and \Cref{lem:late-marked-cost} follows because
\[
    \sum_{f \in E(T)} c(f)\bigl(1 + \sigma(B_f)\bigr) = c_J + L.
\]

\begin{lemma}
    \label{lem:no-mark-probability}
    For every $t \ge 1$ and every nonempty $B \subseteq J$,
    \begin{equation}
        \label{eq:late-branch-probability}
        e^{-\mu(B)t} \le e^{-t}
        \qquad\text{and}\qquad
        e^{-\mu(B)t} \le \frac{e^{-t}}{2}(1 + \sigma(B)).
    \end{equation}
\end{lemma}
\begin{proof}
    The groups containing one fixed member of $B$ have total weight one, so $\mu(B) \ge 1 \ge \sigma(B)$.
    This gives the first bound.
    Since $B$ is a nonempty subset of the group $J$, it is itself a group, so~\Cref{eq:group-lp} gives $\mu(B) \ge 2 - \sigma(B)$.
    For $t \ge 1$ we have $e^{(\mu(B) - 1)t} \ge 1 + (\mu(B) - 1)t \ge \mu(B)$, so
    \[
        e^{-\mu(B)t} \le \frac{e^{-t}}{\mu(B)}
        \le \frac{e^{-t}}{2 - \sigma(B)}
        \le \frac{e^{-t}}{2}(1 + \sigma(B)).
    \]
    The last inequality follows from $(2 - \sigma)(1 + \sigma) = 2 + \sigma(1 - \sigma) \ge 2$ for $0 \le \sigma \le 1$.
\end{proof}

The integral in~\Cref{lem:marked-threshold} weights every component at every threshold.
We bound such an integral edge by edge, using only the tree $T$.

\begin{lemma}
    \label{lem:charging}
    Let $w$ assign a weight $w(B) \in [0,1]$ to every nonempty $B \subseteq J$. Then
    \[
        \int_0^\infty \sum_{B \in \mathcal B(z)} w(B)\,dz \le \sum_{f \in E(T)} c(f)\,\max\{1,\, 2w(B_f)\},
    \]
    where $B_f$ is the set of terminals that $f$ separates from $r$.
\end{lemma}
\begin{proof}
    Fix a threshold $z$.
    For the terminal set $C$ of each component at this threshold, let $X_C$ be the set of vertices of $T$ within distance $z/2$ of a terminal in $C$.
    If two terminals are within $z/2$ of the same vertex, their distance in $T$ is at most $z$, so the sets $X_C$ are disjoint and the terminals in $X_C$ are precisely those in $C$.
    For $B \in \mathcal B(z)$, at least one edge leaves $X_B$, since $X_B$ contains a terminal and omits $r$.

    Divide $w(B)$ equally among the edges leaving $X_B$, charging their endpoints inside $X_B$.
    If at least two edges leave, each charged endpoint receives at most $w(B)/2 \le 1/2$.
    If only one edge $f$ leaves, then $X_B$ consists of all the vertices that $f$ separates from $r$, so $B = B_f$ and the charge is $w(B_f)$.
    By disjointness, each endpoint of an edge $f$ receives at most $\max\{1/2,\, w(B_f)\}$.
    So if $n_f(z) \in \{0,1,2\}$ is the number of endpoints of $f$ that are charged at threshold $z$, then
    \begin{equation}
        \label{eq:charge-at-threshold}
        \sum_{B \in \mathcal B(z)} w(B) \;\le\; \sum_{f \in E(T)} n_f(z)\,\max\{1/2,\, w(B_f)\}.
    \end{equation}

    It remains to show that $\int_0^\infty n_f(z)\,dz \le 2c(f)$ for every edge $f = vw$.
    Let $v'$ and $w'$ be terminals nearest to $v$ and to $w$, at distances $a(v)$ and $a(w)$,
    and let $z_f = a(v) + c(f) + a(w)$ be the length of the walk from $v'$ through $f$ to $w'$, as in~\Cref{fig:merge}.

    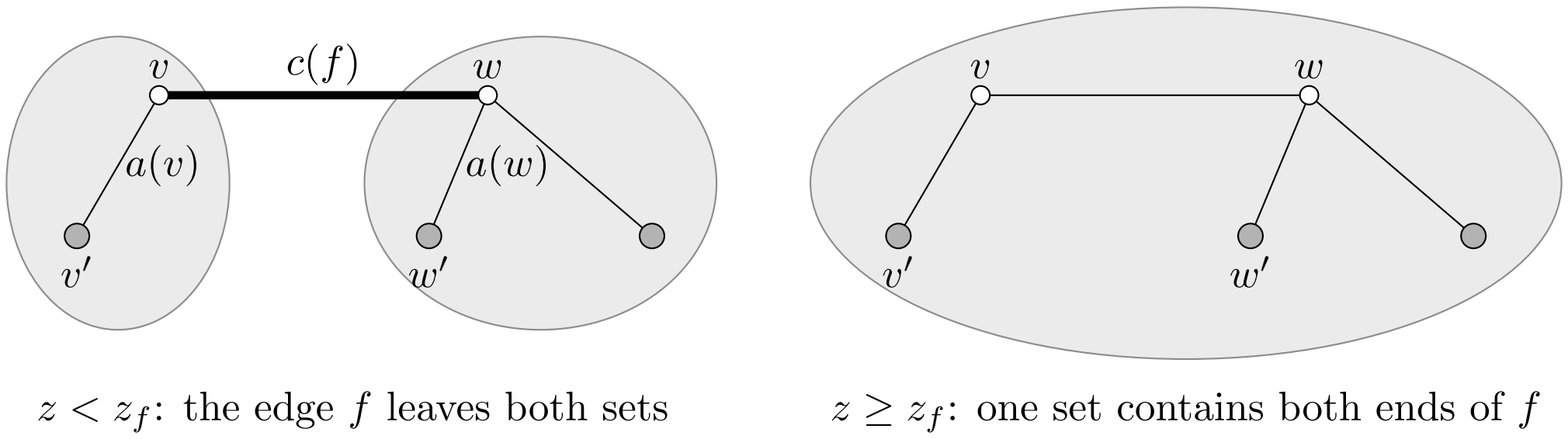
\begin{figure}[ht]
        \centering
        \begin{tikzpicture}[
            term/.style={circle, draw, fill=black!30, inner sep=0pt, minimum size=6pt},
            stein/.style={circle, draw, fill=white, inner sep=0pt, minimum size=4.5pt},
            blob/.style={fill=black!8, draw=black!45},
            lab/.style={font=\small, inner sep=1.5pt}]
            \path[blob] (0.75,0.45) ellipse [x radius=0.95, y radius=1.25];
            \path[blob] (4.35,0.45) ellipse [x radius=1.5, y radius=1.25];
            \draw (1.1,1.2) -- node[right, lab] {$a(v)$} (0.4,0.0);
            \draw (3.9,1.2) -- node[right, lab] {$a(w)$} (3.4,0.0);
            \draw (3.9,1.2) -- (5.3,0.0);
            \draw[line width=2pt] (1.1,1.2) -- node[above, lab] {$c(f)$} (3.9,1.2);
            \node[stein, label={[lab]above:$v$}] at (1.1,1.2) {};
            \node[stein, label={[lab]above:$w$}] at (3.9,1.2) {};
            \node[term, label={[lab]below:$v'$}] at (0.4,0.0) {};
            \node[term, label={[lab]below:$w'$}] at (3.4,0.0) {};
            \node[term] at (5.3,0.0) {};
            \node[lab] at (2.75,-1.5) {$z < z_f$: the edge $f$ leaves both sets};
            \begin{scope}[xshift=7.0cm]
                \path[blob] (2.85,0.45) ellipse [x radius=3.2, y radius=1.5];
                \draw (1.1,1.2) -- (0.4,0.0);
                \draw (3.9,1.2) -- (3.4,0.0);
                \draw (3.9,1.2) -- (5.3,0.0);
                \draw (1.1,1.2) -- (3.9,1.2);
                \node[stein, label={[lab]above:$v$}] at (1.1,1.2) {};
                \node[stein, label={[lab]above:$w$}] at (3.9,1.2) {};
                \node[term, label={[lab]below:$v'$}] at (0.4,0.0) {};
                \node[term, label={[lab]below:$w'$}] at (3.4,0.0) {};
                \node[term] at (5.3,0.0) {};
                \node[lab] at (2.85,-1.5) {$z \ge z_f$: one set contains both ends of $f$};
            \end{scope}
        \end{tikzpicture}
        \caption{An edge $f = vw$ and the terminals $v'$ and $w'$ nearest to its ends.
        Once $z$ reaches the length $z_f = a(v) + c(f) + a(w)$ of the walk from $v'$ to $w'$,
        these two terminals are in the same component, and $f$ no longer leaves a set.}
        \label{fig:merge}
    \end{figure}

    The edge $f$ can be charged at $v$ only when $2a(v) \le z < z_f$, and at $w$ only when $2a(w) \le z < z_f$.
    The lower bounds hold because $v$ lies in a set only if some terminal is within $z/2$ of it.

    For the upper bound, suppose $z \ge z_f$.
    Then $v'$ and $w'$ are within distance $z$ of each other, so they are in the same component $C$, as on the right of~\Cref{fig:merge}.
    The vertex $v$ splits the walk from $v'$ to $w'$ into two parts of total length $z_f$, so it is within $z_f/2 \le z/2$ of $v'$ or of $w'$.
    The same holds for $w$.
    Both ends of $f$ therefore lie in $X_C$, and $f$ leaves no set.

    So $v$ is charged only on an interval of length $z_f - 2a(v)$, and $w$ only on one of length $z_f - 2a(w)$, which gives
    \[
        \int_0^\infty n_f(z)\,dz \;\le\; (z_f - 2a(v)) + (z_f - 2a(w)) \;=\; 2c(f).
    \]
    Integrating~\eqref{eq:charge-at-threshold} over $z$ now proves the lemma:
    \[
        \int_0^\infty \sum_{B \in \mathcal B(z)} w(B)\,dz
        \;\le\; \sum_{f \in E(T)} \max\{1/2,\, w(B_f)\} \int_0^\infty n_f(z)\,dz
        \;\le\; \sum_{f \in E(T)} c(f)\max\{1,\, 2w(B_f)\}.
        \qedhere
    \]
\end{proof}

\begin{lemma}
    \label{lem:late-marked-cost}
    For every $t \ge 1$, the expected price satisfies $P(t) \le e^{-t}(c_J + L)$.
\end{lemma}
\begin{proof}
    After rewriting
    \[ \bigl|\{B \in \mathcal B(z) : B \cap Y_t = \varnothing\}\bigr| = \sum_{B \in \mathcal{B}(z)} 1[B \cap Y_t = \varnothing]
    \]
    in \Cref{lem:marked-threshold} and then taking expectations, we bound $P(t) = \EE[\phi_J(Y_t)]$ by
    \[
        \int_0^\infty \sum_{B \in \mathcal B(z)} \EE[1[B \cap Y_t = \varnothing]]\,dz = \int_0^\infty \sum_{B \in \mathcal B(z)} e^{-\mu(B)t}\,dz.
    \]
    The last equality holds because $B$ contains no mark at time $t$ exactly when no group meeting $B$ has rung by time $t$, and the clocks of these groups are independent with total rate $\mu(B)$.

    Write the integrand as $e^{-t}w(B)$ with $w(B) = e^{-(\mu(B) - 1)t}$.
    By~\Cref{lem:no-mark-probability}, $w(B) \le 1$ and $2w(B_f) \le 1 + \sigma(B_f)$.
    \Cref{lem:charging} therefore gives
    \[
        P(t) \le e^{-t}\sum_{f \in E(T)} c(f)\max\{1,\, 2w(B_f)\} \le e^{-t}\sum_{f \in E(T)} c(f)(1 + \sigma(B_f)) = e^{-t}(c_J + L). \qedhere
    \]
\end{proof}

\subsection{The approximation factor}\label{sec:group-factor}

We now integrate the two bounds.

\begin{proposition}
    \label{prop:group-bound}
    For every $J \in \mathcal J$ with $x_J > 0$, the expected charge to $J$ is at most $(1 + 1/e)x_J c_J$.
\end{proposition}
\begin{proof}
    Integrating~\Cref{lem:root-path-cost} up to $t = 1$ and~\Cref{lem:late-marked-cost} for $t \geq 1$ gives
    \begin{align*}
        \int_0^1 P(t)\,dt &\le c_J - L\int_0^1 (1 - e^{-t})\,dt = c_J - L/e,\\
        \int_1^\infty P(t)\,dt &\le (c_J + L)\int_1^\infty e^{-t}\,dt = (c_J + L)/e.
    \end{align*}
    Adding gives $\int_0^\infty P(t)\,dt \le (1 + 1/e)c_J$ and multiplying by $x_J$ then applying~\Cref{prop:group-charge} proves the claim.
\end{proof}

\begin{corollary}
    \label{cor:random-cost}
    The expected total purchase cost of~\Cref{alg:bounded} satisfies
    \[
        \EE[\alg] \le (1 + 1/e)\sum_{J \in \mathcal J} x_J c_J \le (1 + 1/e + \eta)\opt.
    \]
\end{corollary}
\begin{proof}
    Sum~\Cref{prop:group-bound} over the positive-weight groups and apply the LP bound from~\Cref{lem:lp-bound}.
    Since $\ell \ge 3\rho/\eta$ and $1 + 1/e < 3/2$, we have $(1 + 1/e)(1 + 2\rho/\ell) \le 1 + 1/e + \eta$.
\end{proof}

    \section{Derandomization}\label{sec:derandomization}
    In this section, we give a deterministic algorithm whose total purchase cost is at most $\EE[\alg]$.
For any $Y \subseteq U$, let $\Phi(Y)$ be the expected cost of all remaining purchases
if we start with exactly the terminals in $Y$ marked.
We give each group $J$ of positive weight meeting $U \setminus Y$ a fresh independent exponential clock
of rate $x_J$ and process these groups as in~\Cref{alg:bounded}.
In particular,
\[
    \Phi(\varnothing) = \EE[\alg] \qquad\text{and}\qquad \Phi(U) = 0.
\]
Suppose that the marked set in a run of~\Cref{alg:bounded} is $Y$.
No group meeting $U \setminus Y$ has rung yet, since a group marks all its members when it rings.
By memorylessness, conditional on the rings so far, the remaining waiting times of these groups
are independent exponentials with their original rates.
Thus $\Phi(Y)$ is the conditional expected cost of the remaining purchases.
We first show how to compute $\Phi(Y)$.

\begin{lemma}
    \label{lem:evaluate-potential}
    Given the optimal solution $x$ to~\Cref{eq:group-lp} computed in~\Cref{sec:group-lp},
    we can compute $\Phi(Y)$ exactly for any $Y \subseteq U$ in polynomial time for fixed $\ell$.
\end{lemma}
\begin{proof}
    We compute the expected charge to each group separately, by dynamic programming over the subsets of the group.
    Fix a group $J$ of positive weight and let $B = J \setminus Y$ be its unmarked members.
    Since the price of $J$ depends only on which of its members are marked,
    its expected charge depends on $Y$ only through $B$.
    We may therefore define
    \[
        F_J(B) = \EE[\text{charge to } J \text{ when its unmarked members are } B].
    \]
    In particular, $F_J(\varnothing) = 0$.
    By linearity of expectation, $\Phi(Y) = \sum_{J:\,x_J > 0} F_J(J \setminus Y)$.

    For nonempty $B$, the clocks of groups meeting $B$ have total rate $\mu(B)$.
    Each such group $J'$ of positive weight is the first to ring among them with probability $x_{J'}/\mu(B)$.
    If $J' = J$, the marked members of $J$ are still $J \setminus B$, and the charge is $\phi_J(J \setminus B)$.
    If $J' \ne J$, the unmarked members of $J$ become $B \setminus J'$.
    The groups meeting $B \setminus J'$ are still waiting,
    so the expected charge to $J$ is then $F_J(B \setminus J')$.
    Conditioning on $J'$ gives
    \begin{equation}
        \label{eq:group-recurrence}
        F_J(B) = \frac{x_J}{\mu(B)}\phi_J(J \setminus B)
        + \sum_{\substack{J' \ne J\\ J' \cap B \ne \varnothing}} \frac{x_{J'}}{\mu(B)}F_J(B \setminus J').
    \end{equation}

    Each $B \setminus J'$ in the sum is a proper subset of $B$, so we can compute $F_J(B)$ in increasing order of $|B|$.
    In total there are at most $2^{2\ell - 2}|\mathcal J|$ entries.
    Each purchase involves at most $2\ell-1$ terminals after contraction, so for fixed $\ell$
    we can compute all purchase costs in polynomial time~\cite{DW71}.
    Each entry sums at most $|\mathcal J|$ terms and the recurrence has depth at most $2\ell-2$,
    so all entries are rationals of polynomial size and all values $F_J(B)$ can be computed in polynomial time.
\end{proof}

\begin{lemma}
    \label{lem:rounding}
    There is a deterministic version of~\Cref{alg:bounded} with total purchase cost at most $\EE[\alg]$
    and polynomial running time for fixed $\ell$.
\end{lemma}
\begin{proof}
    We construct an algorithm that processes the groups in a deterministic order.
    After selecting any group $J$, we buy edges using the same rule as \Cref{alg:bounded}.

    Let $Y$ be the set of marked terminals at some point in the execution of the algorithm.
    Conditioning on the group making the next purchase in~\Cref{alg:bounded} expresses $\Phi(Y)$ as a weighted average
    of $\phi_J(Y) + \Phi(Y \cup J)$ over the positive-weight groups meeting $U \setminus Y$.
    Thus, at least one such group has $\phi_J(Y) + \Phi(Y \cup J) \le \Phi(Y)$.
    Our deterministic algorithm chooses any such group $J$.
    Summing over all purchases bounds the total cost by $\Phi(\varnothing) - \Phi(U) = \EE[\alg]$.
    For fixed $\ell$, we can check all groups in polynomial time by~\Cref{lem:evaluate-potential},
    and there are at most $|U|$ purchases since each marks a new terminal.
\end{proof}

For fixed $\rho$ and $\eta$, the parameter $\ell = \ceil{3\rho/\eta}$ is constant,
so the deterministic algorithm runs in polynomial time.
Combining~\Cref{lem:rounding,cor:random-cost} gives an approximation factor of $1 + 1/e + \eta$.
The sharper bound on $\EE[\alg]$ in~\Cref{app:group-cost} gives~\Cref{lem:bounded}.

    {\small
        \bibliographystyle{alphaurl}
        \bibliography{ian}
    }

    \clearpage
    \appendix
    \section{Stopping at the path of an unmarked terminal}\label{app:group-cost}

In this section, we give a tighter analysis of \Cref{alg:bounded}.
The argument in~\Cref{sec:guarantee} shows that for any $\alpha$,
a bound of $\int_0^\infty P(t)\,dt \le \alpha c_J$ for every group $J$ of positive weight
implies $\EE[\alg] \le (\alpha+\eta)\opt$.
We continue the analysis to show $\int_0^\infty P(t)\,dt \le 1.287488 c_J$.
Together with~\Cref{lem:rounding}, this proves~\Cref{lem:bounded}.

\boundedlemma*

The improvement over~\Cref{eq:P_bound} comes from sharing paths.
On the way to a marked terminal, we can stop as soon as we meet another
unmarked terminal's path to a mark. The difficulty is to shorten several paths
at once while keeping every unmarked terminal connected to a mark or to $r$.

\subsection{A bound on the cost of a forest}\label{stop:comparison}

Fix a group $J$ of positive weight and a minimum Steiner tree $T$ in $G$
spanning $J\cup\{r\}$, as in~\Cref{sec:root-paths}.
We call $r$ the \emph{outlet} and the members of $J$ the \emph{terminals} of $T$.
The outlet is always available as an attachment point.
We refer to a marked terminal as a \emph{mark}.

Each clock in~\Cref{alg:bounded} marks a subset of $J$ when it rings.
We can ignore clocks whose groups are disjoint from $J$, but we keep the clock of $J$ itself.
The only LP constraint we use in the analysis of $T$ is that the clocks
covering each terminal have total rate one.

Set $p=e^{-t}$ and $q=1-p$. At time $t$, each terminal is unmarked with probability $p$.
For any nonempty set $S$ of terminals,
\[
    \Pr[\text{every terminal in } S \text{ is unmarked}]
    = e^{-\mu(S)t}=p^{\mu(S)},
\]
since this event occurs exactly when none of the clocks meeting $S$ have rung.
In particular, two terminals are both unmarked with probability at least $p^2$,
since the total rate meeting either of them is at most two.

Let $Q_T(p)$ be the expected minimum cost of a forest in $T$
connecting each unmarked terminal to a mark or to the outlet.
By~\Cref{lem:group-forest}, $P(t)\le Q_T(e^{-t})$.
Changing variables gives
\[
    \int_0^\infty P(t)\,dt \le \int_0^1 Q_T(p)\,\frac{dp}{p}.
\]
Set
\[
    \gamma=\frac{6035099}{4687500}-1<0.287488.
\]
Since $c(T)=c_J$, the following proposition gives the bound we need.

\begin{proposition}\label{stop:tree}
    Let $T$ be a tree with nonnegative edge lengths, an outlet, and a set of terminals.
    Suppose independent exponential clocks mark subsets of the terminals,
    with total rate one at each terminal. Then
    \[
        \int_0^1 Q_T(p)\,\frac{dp}{p}
        \le (1+\gamma)c(T).
    \]
\end{proposition}

\paragraph{Proof overview.}
As in~\Cref{sec:guarantee}, we can choose a different forest at each time
because these forests are used only in the analysis.
We split the integral at $s=4/25$, recalling that $p$ decreases with time.
\begin{itemize}
    \item At early times ($s\le p\le 1$), we let paths from unmarked terminals
    merge on the way to the outlet. At each fork we decide
    whether to continue toward the outlet or connect to a mark below the fork.
    \item At late times ($0<p<s$), we look for a nearby mark.
    We can shorten the search by stopping at another terminal's path,
    or by going up one edge to look in a neighboring branch.
\end{itemize}
An edge that we can omit at early times may be just the edge we need to reach a mark at late times.
We therefore bound the \emph{sum} of the two costs at each fork.
We give each edge a budget of $1+\gamma$ times its length and pass unused budget
from the leaves toward the outlet.
In~\Cref{stop:balance} we specify how much each branch must pass on
and derive the value of $\gamma$.

\subsection{Reducing the tree}\label{stop:reductions}

Root $T$ at the outlet and keep only the paths from terminals to the outlet.
Move each internal terminal to a new leaf joined to it by an edge of length zero.
If the outlet has several children, give them a common parent joined to the outlet
by an edge of length zero. Whenever a vertex has more than two children, group
two of them under a new vertex in the same way. Suppress nonterminal vertices
of degree two other than the outlet.
We can recover a forest in the original tree by contracting the added edges
and expanding the suppressed paths. Thus, when there is at least one terminal,
the outlet has one child, the terminals are leaves, and every other vertex
has two children. We call such a vertex a \emph{fork}.

Each edge defines a \emph{branch} consisting of that edge and everything below it.
The upper endpoint of the edge is the \emph{top} of the branch.
A branch consisting of a single leaf edge is a \emph{twig}.
In an \emph{internal branch} $X$, the edge from its top to its first fork is its \emph{stem}.
The two branches starting at this fork are the children of $X$.
We say that $X$ is entirely unmarked if all its terminals are unmarked.

\paragraph{The induction hypothesis.}
We prove~\Cref{stop:tree} by induction on the number of terminals.
One of our reductions detaches a branch from the rest of the tree.
A path in the detached branch may end at its new outlet, in which case
we may have to buy an additional edge to reach a mark in the original tree.
To account for this edge, we strengthen the proposition as follows.

Fix a fee $b\ge 0$ and a terminal outside $T$.
This exterior terminal has total rate one and may share clocks with the terminals of $T$.
If the exterior terminal is marked and the forest uses the outlet to serve any unmarked terminal,
we pay $b$ once, regardless of how many paths use the outlet.
Include this fee in the cost being minimized in $Q_T(p)$.
We claim that the same bound $(1+\gamma)c(T)$ holds provided the nearest terminal
is at distance at least $Kb$ from the outlet, where
\[
    h=1-s,\qquad K=\frac{h^2/2+h^3/3-h^4/4}{\gamma-s},
    \qquad 3<K<\frac{17}{5}.
\]
We explain the choice of $K$ in~\Cref{stop:outlet}. The original statement has $b=0$.

The cost is zero if there are no terminals. If there is one terminal at distance $d$,
the probability that it is unmarked and the exterior terminal is marked is at most
$p-p^2=pq$. Thus the integral is at most
\[
    \int_0^1 (pd+pqb)\,\frac{dp}{p}=d+\frac b2\le (1+\gamma)d,
\]
where we used $d\ge Kb$ and $1/(2K)\le\gamma$.

\paragraph{Two reductions.}
Both reductions apply the induction hypothesis to smaller trees.
In each tree we keep the original clocks, restricting the set of terminals
marked by each clock. We combine the resulting forests for the same clock outcomes,
so we need no independence between the smaller trees.

\begin{enumerate}
    \item \emph{Removing one of two sibling leaves.}
    Suppose two leaves $u,v$ share a fork and $\mu(\{u,v\})\le 7/5$.
    Remove the longer twig, say the one ending at $u$, and apply induction.
    If $u$ is unmarked, restore its twig. If $v$ is also unmarked, its path
    already passes through the fork. Otherwise, add the twig of $v$ to reach a mark.
    Writing $\lambda=\mu(\{u,v\})$, we restore the first twig with probability $p$
    and need the second with probability $p-p^\lambda$.
    The extra cost per unit of length removed is at most
    \[
        \int_0^1(2p-p^\lambda)\,\frac{dp}{p}
        =2-\frac1\lambda\le\frac97<1+\gamma .
    \]

    \item \emph{Detaching a branch far from its sibling.}
    Suppose a twig of length $x$ shares a fork with a branch whose nearest
    terminal is farther than $Kx$ from the fork. Detach this branch, keeping the twig
    in the upper tree. Apply induction to the detached branch with the fork as
    outlet, the twig's terminal as exterior terminal, and fee $x$.
    The distance condition holds by construction.
    Apply induction to the upper tree with its original outlet and fee.

    If the twig's terminal is unmarked, its path in the upper tree passes through
    the fork, so any path ending there in the detached branch can use that connection.
    If the terminal is marked, the fee in the detached branch pays for its twig
    whenever we need it. The two trees partition the edges of $T$,
    so their bounds sum to $(1+\gamma)c(T)$.
\end{enumerate}
In both reductions we retain a nearest terminal in the upper tree
and create no new use of its outlet. We may therefore assume from now on
that neither reduction applies.

\paragraph{The contribution of an entirely unmarked branch.}
Call the integral of an event's probability against $dp/p$ over $(0,s)$ its \emph{late mass}.
Write $\mu(X)$ for the total rate meeting the terminals of $X$.
The late mass of the event that $X$ is entirely unmarked is
\[
    I_X=\int_0^s p^{\mu(X)}\,\frac{dp}{p}=\frac{s^{\mu(X)}}{\mu(X)}.
\]
For a twig, $I_X=s$. Every internal branch contains two sibling leaves.
Since the first reduction does not apply, their total meeting rate exceeds $7/5$, so
\begin{equation}\label{stop:mass}
    I_X\le \frac57 s^{7/5}<\frac{2}{35}
    \qquad\text{for every internal branch }X.
\end{equation}
The last inequality follows from $s^2<1/32$.
We will also use the fact that the event that two given terminals are both unmarked
has late mass at least $\delta=\int_0^s p^2\,dp/p=s^2/2$.

\begin{figure}[ht]
    \centering
    \begin{tikzpicture}[x=1cm,y=1cm,font=\small,
        fork/.style={circle,fill,inner sep=1.45pt},
        leaf/.style={circle,draw,fill=white,inner sep=2pt}]
        \coordinate (p) at (0,2.8);
        \coordinate (f) at (0,1.5);
        \coordinate (a) at (-2.3,.65);
        \coordinate (b) at (2.3,.65);
        \draw[thick] (p)--node[right] {$w_X$} (f);
        \draw[thick,blue!65!black] (f)--node[above left] {$t_i=x$} (a)--(-3.6,-.2);
        \draw[thick,blue!65!black] (f)--node[above right] {$t_j=x+g$} (b)--(4,-.35);
        \draw (a)--(-.85,-.65) (b)--(.7,-.85);
        \node[fork,label=above:{top of $X$}] at (p) {};
        \node[fork] at (f) {};
        \node at (0,.72) {fork of $X$};
        \node[fork] at (a) {};
        \node[fork] at (b) {};
        \node[leaf,label=below:{representative of $i$ and $X$}] at (-3.6,-.2) {};
        \node[leaf,label=below:{representative of $j$}] at (4,-.35) {};
        \node[leaf] at (-.85,-.65) {};
        \node[leaf] at (.7,-.85) {};
    \end{tikzpicture}
    \caption{The blue paths run from the fork of $X$ to the two child representatives.
    Their lengths are $t_i$ and $t_j$. The stem of $X$ adds $w_X$ to the shorter distance.}
    \label{fig:stop-fork}
\end{figure}
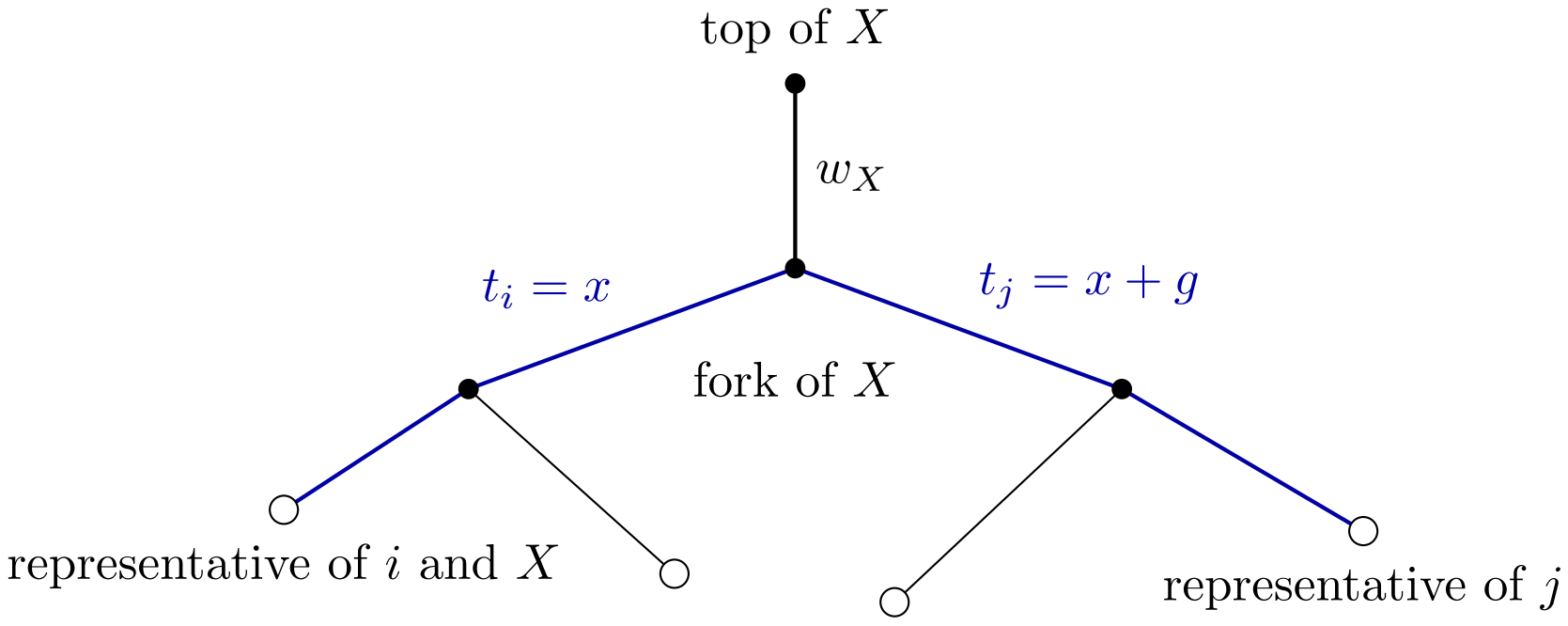

\paragraph{Distances at a fork.}
For each branch $X$, choose a terminal in $X$ nearest to its top as its
\emph{representative}. Write $t_X$ for this distance.
At a fork, take the nearer of the two child representatives, breaking ties consistently.
For an internal branch $X$ with stem length $w_X$, let $H_X$ be the distance
from its fork to its representative. Order the children $i,j$ as in~\Cref{fig:stop-fork}, so
\[
    t_i=x,\qquad t_j=x+g,\qquad H_X=x,\qquad t_X=x+w_X.
\]
Here $g\ge 0$ is the difference between the two distances.
We often write $w=w_X$ when working at this fork.

Replacing the stem by a path from the fork to the nearer representative costs
$x$ but saves $w$. Write $z=\min\{w,x\}$ for the part of $x$ covered by this saving
and call the remainder the \emph{residual length},
\[
    r_X=x-z=(x-w)_+,\qquad\text{where } y_+=\max\{y,0\}.
\]
For a twig $X$, $t_X$ is its length and we set $H_X=r_X=0$.

\subsection{Early times. When to connect to a mark}\label{stop:early}

Fix $s\le p\le1$ and the set of marked terminals.
We construct a forest from the leaves up. In a branch $X$, an \emph{open} forest
connects each unmarked terminal to a mark in $X$ or to the top of $X$.
A \emph{closed} forest connects each unmarked terminal to a mark in $X$.

Consider first a fork with two twigs. Suppose the nearer terminal, at distance $x$,
is marked and the other is unmarked. After buying the unmarked terminal's twig,
we can either buy the stem for $w$ or reach the mark for $x$.
If $w<x$, we buy the stem. If we later need a closed forest while processing
an ancestor, we can replace the stem by the path to the mark for just $x-w$ more.

\paragraph{The construction.}
For each branch $X$ we compute two nonnegative quantities $O_X$ and $Y_X$.
We maintain the following guarantees.
\begin{itemize}
    \item There is an open forest of cost at most $O_X$.
    If $Y_X>0$, this forest includes the stem of $X$.
    \item If the representative of $X$ is marked, there is a closed forest
    of cost at most $O_X+Y_X$, where $Y_X\le r_X$.
\end{itemize}
We can replace the entire open forest when we close a branch.
All these choices concern the comparison forest for a single marked set.

For a twig $X$, buy its edge exactly when its terminal is unmarked.
Let $O_X$ be the resulting cost and set $Y_X=0$.
Now consider an internal branch $X$ with children $i,j$ as in~\Cref{fig:stop-fork}.
We also use $i,j$ to denote their representatives.
Start with the two open forests and write
\[
    S=Y_i+Y_j,\qquad N=r_i+r_j,\qquad v=\max\{r_i,r_j\}.
\]
Suppose first that $i$, the representative of $X$, is marked.
We can close $X$ by adding the path of length $x$ from its fork to $i$.
If $j$ is also marked, we have two further options.
\begin{itemize}
    \item Close the two children separately for an additional cost of at most $S$.
    \item If $S>v$, then both $Y_i$ and $Y_j$ are positive.
    Hence both child stems are already present. Reaching $i$ from the fork of $X$
    now costs at most $H_i$ extra, and reaching $j$ costs at most $H_j$ extra.
    We take the cheaper path.
\end{itemize}
In particular, when both representatives are marked we can close for at most
$\max\{v,\min\{H_i,H_j\}\}$ extra, using the first option for $S\le v$ and the second otherwise.
Combining these bounds and using $S\le N$, put
\[
    k=\min\{x,N,\max\{v,\min\{H_i,H_j\}\}\},\qquad
    Z=\begin{cases}
        x & \text{if $j$ is unmarked},\\
        \min\{k,S\} & \text{if $j$ is marked}.
    \end{cases}
\]
When $i$ is marked, we can close $X$ for a total cost of at most $O_i+O_j+Z$.
We close immediately if $Z\le w$ and buy the stem otherwise.
When $i$ is unmarked, we always buy the stem. Thus we set
\[
    O_X=O_i+O_j+
    \begin{cases}
        w & \text{if $i$ is unmarked},\\
        \min\{w,Z\} & \text{if $i$ is marked},
    \end{cases}
    \qquad Y_X=(Z-w)_+ .
\]
Indeed, $\min\{w,Z\}+Y_X=Z$, and $Y_X\le(x-w)_+=r_X$.
If $Y_X>0$, we buy the stem in either case. This proves the two guarantees.

\paragraph{Dependence between branches.}
We define $Y_X$ even when $i$ is unmarked. This makes $Y_X$ nondecreasing
in the set of unmarked terminals, by induction on the formula for $Z$.
Also, $Y_X=r_X$ whenever $j$ is unmarked, so $\Pr[Y_X=r_X]\ge p$.
The same probability bound holds trivially on a twig.

Although different branches can share clocks, the indicators that individual clocks
have not rung are independent. Two events that are both increasing in these indicators
have intersection probability at least the product of their probabilities.
The same holds for two decreasing events.
Indeed, condition on one indicator and apply induction to the others.
The two conditional probabilities are monotone in the same direction in the remaining
indicator, so their covariance is nonnegative.
In particular, $Y_i=r_i$ and $Y_j=r_j$ hold simultaneously with probability at least $p^2$.

\paragraph{Accounting for the cost of closing a branch.}
The parent may have to pay for closing a child. To account for this cost
when we analyze the child, we add the following potential to $\EE[O_X]/p$,
suppressing the dependence on $p$.
\begin{equation}\label{stop:early-price}
    \Psi_X=q^3t_X+\frac{q^2}{p}\EE[Y_X]-pq^2r_X .
\end{equation}
The factor $q^2$ in the middle term is the probability that both representatives
are marked if they are independent. We will see below why the same coefficient
suffices when clocks are shared. Since $\EE[Y_X]\ge pr_X$, the last two terms
together contribute at least $(q^2-pq^2)r_X=q^3r_X$.
This matches the coefficient of $t_X$.

Define the \emph{early charge} of an internal branch $X$ by
\[
    \mathcal E_X=\int_s^1\left(
        \frac{\EE[O_X-O_i-O_j]}{p}+\Psi_X-\Psi_i-\Psi_j
    \right)dp .
\]
On a twig, omit the child terms. Summing over all branches leaves only the
expected open cost and the potential of the branch ending at the outlet.
For the integrals that occur in the charge, write
\[
    L=\int_s^1 q^3\,dp=\frac{h^4}{4},\qquad
    \tau=\int_s^1 pq^2\,dp=\frac{h^3}{3}-L,\qquad
    E=\int_s^1 pq^3\,dp=L-\frac{h^5}{5}.
\]
A twig has early charge $(h+L)t_X$ since it is bought with probability $p$.
For an internal branch put $M_X=\min\{w_X,r_X\}$, and put $M_X=0$ on a twig.
We use $M_X$ to bound the cost of having to close two children at the same fork.

\begin{lemma}\label{stop:early-cost}
    Let $B=h+h^2/2+\tau$. At each internal branch $X$,
    \begin{equation}\label{stop:early-bound}
        \begin{aligned}
            \mathcal E_X\le{}& Bz+(h+L)(w-z)-Lg\\
                &-(\tau-\delta+I_X)(z-N)_+-L(v-x)_++E\min\{M_i,M_j\}.
        \end{aligned}
    \end{equation}
\end{lemma}
\begin{proof}
    We first bound the expected extra cost at the fork. We then subtract
    the amounts already included in the two child potentials.
    Finally, we use the clocks shared by $i$ and $j$ to obtain the term involving $I_X$.

    \smallskip
    \noindent\emph{Cost at the fork.}
    If $w>x$, each unit of length beyond $x$ increases $O_X$ only when $i$ is unmarked,
    increases $t_X$ by one, and leaves $Y_X=r_X=0$.
    This gives $(h+L)(w-z)$, so we may take $w=z$ for the rest of the proof.

    Put $F(y)=\Pr[S>y]$ and $d=\min\{z,k\}$.
    We use $\EE[A]=\int_0^\infty\Pr[A>y]\,dy$ for a nonnegative random variable $A$.
    For $0<y<z$, the extra cost $O_X-O_i-O_j$ is at most $y$ if both
    representatives are marked and $S\le y$. All three events are decreasing
    in the indicators of clocks that have not rung. Their intersection thus
    has probability at least $q^2(1-F(y))$. For $y\ge k$, it suffices that
    both representatives are marked. Since $(1-q^2)/p=1+q$, we obtain
    \[
        \frac{\EE[O_X-O_i-O_j]}{p}
        \le (1+q)z+\frac{q^2}{p}\int_0^d F(y)\,dy .
    \]
    Similarly, for $0<y<k$, $\Pr[Z>y]\le 1-q(1-F(y))=p+qF(y)$,
    now using only the mark at $j$. For $k\le y<x$, $\Pr[Z>y]=p$. Thus
    \[
        \EE[Y_X]=\int_z^x\Pr[Z>y]\,dy
        \le p(x-z)+q\int_d^k F(y)\,dy .
    \]

    \noindent\emph{Subtracting the child potentials.}
    The child means sum to $\EE[S]=\int_0^N F(y)\,dy$.
    Also $t_X-t_i-t_j=z-x-g$ and $r_X-r_i-r_j=x-z-N$.
    Substituting into~\eqref{stop:early-price}, the terms in $x-z$ cancel
    since $-q^3+q^2-pq^2=0$. The integrand of $\mathcal E_X$ is therefore at most
    \begin{equation}\label{stop:levels}
        (1+q)z-q^3g+pq^2N
        -\frac{q^2}{p}\left(\int_k^N F(y)\,dy+p\int_d^k F(y)\,dy\right).
    \end{equation}

    To reduce the term $pq^2N$ to $pq^2\min\{z,N\}$, we need a contribution
    of $p^2$ per unit of $y$ in the parentheses for $z<y<N$.
    We have $F(y)\ge p^2$ for $y<N$ since both children attain their upper
    bounds together with probability at least $p^2$.
    For $y<v$, the child with larger residual length alone gives $F(y)\ge p$.
    Thus $F(y)$ above $k$ and $pF(y)$ below $k$ give the desired bound,
    with the following two corrections.
    \begin{itemize}
        \item On $\max\{v,z\}<y<k$, we can only guarantee $pF(y)\ge p^3$,
        a loss of at most $p^2q$ per unit. The length $\lambda$ of this interval
        is at most $\min\{M_i,M_j\}$. Indeed, if $\lambda>0$, then
        $\lambda\le N-v=\min\{r_i,r_j\}$.
        Since $k>v$, the definition of $k$ gives $H_i,H_j\ge k$.
        Both residual lengths are positive, so $w_i=H_i-r_i\ge k-v\ge\lambda$,
        and similarly $w_j\ge\lambda$.
        \item If $v>x$, then $k\le x$ and $F(y)\ge p$ on $x<y<v$.
        This gives an extra $p-p^2=pq$ per unit.
    \end{itemize}
    Multiplying by $q^2/p$ and integrating in $p$ gives the corrections
    $E\min\{M_i,M_j\}$ and $-L(v-x)_+$, respectively.
    The integral of the other terms is
    \[
        (h+h^2/2)z-Lg+\tau\min\{z,N\}
        = Bz-Lg-\tau(z-N)_+ .
    \]

    \noindent\emph{The saving from shared clocks.}
    It remains to save $(I_X-\delta)(z-N)_+$.
    Suppose $N<z$. For $N<y<z$, the extra cost exceeds $y$ exactly when
    at least one representative is unmarked, since $k\le N$.
    Let $\sigma$ be the total rate of clocks covering both $i$ and $j$.
    The rate meeting either is $2-\sigma$, so both are unmarked with probability
    $p^{2-\sigma}$. The saving over our earlier bound $1+q$ per unit is
    \[
        (1+q)-\frac{2p-p^{2-\sigma}}p
        =p^{1-\sigma}-p\ge \sigma pq,
    \]
    using $e^u\ge1+u$ and $-\log p\ge q$.
    Since $\mu(X)\ge 2-\sigma$ and $p^{1-\sigma}$ is convex in $\sigma\in[0,1]$,
    \[
        I_X\le\int_0^s p^{1-\sigma}\,dp
        \le (1-\sigma)\delta+\sigma s
        \le \delta+\sigma\int_s^1 pq\,dp .
    \]
    The last step uses $s-\delta\le h^2/2-h^3/3$ at $s=4/25$.
    Thus the integrated saving per unit is at least $I_X-\delta$, as required.
\end{proof}

\subsection{Late times. Shortening the search for a mark}\label{stop:late}

Fix $0<p<s$. We first construct a forest from the leaves up, then shorten some of its paths.
If a branch is entirely unmarked, we connect all its terminals to its top.
If it contains a mark, we connect every unmarked terminal to a mark within the branch.

Buy each twig whose terminal is unmarked. At a fork of an internal branch $X$
with children $i,j$, there are three cases.
\begin{itemize}
    \item If both children are entirely unmarked, buy the stem of $X$.
    \item If both contain marks, their forests already suffice.
    \item If exactly one child is entirely unmarked, add the path from the fork
    to the representative of the other child. This representative is either
    marked or already connected to a mark.
\end{itemize}
Call the path in the last case the \emph{descent from $X$}.
We charge each descent its full length, even if it shares edges with another path.
The late charge of a twig is $st_X$. At the fork of $X$ the charge is
\begin{equation}\label{stop:late-cost}
    R_X=(I_i-I_X)(x+g)+(I_j-I_X)x+I_X w .
\end{equation}
For example, $i$ is entirely unmarked and $j$ contains a mark on an event of
late mass $I_i-I_X$. On this event we descend a distance $x+g$ into $j$.
If the entire tree is unmarked, we account for the outlet fee separately in~\Cref{stop:outlet}.

\paragraph{Stopping at another terminal's path.}
For each internal branch $X$, consider the forks in $X$ incident to a twig.
Choose one closest to the fork of $X$.
Let $D_X$ be the distance between the two forks and fix one twig at the chosen fork.
In particular, $D_X=0$ if $X$ has a twig child.

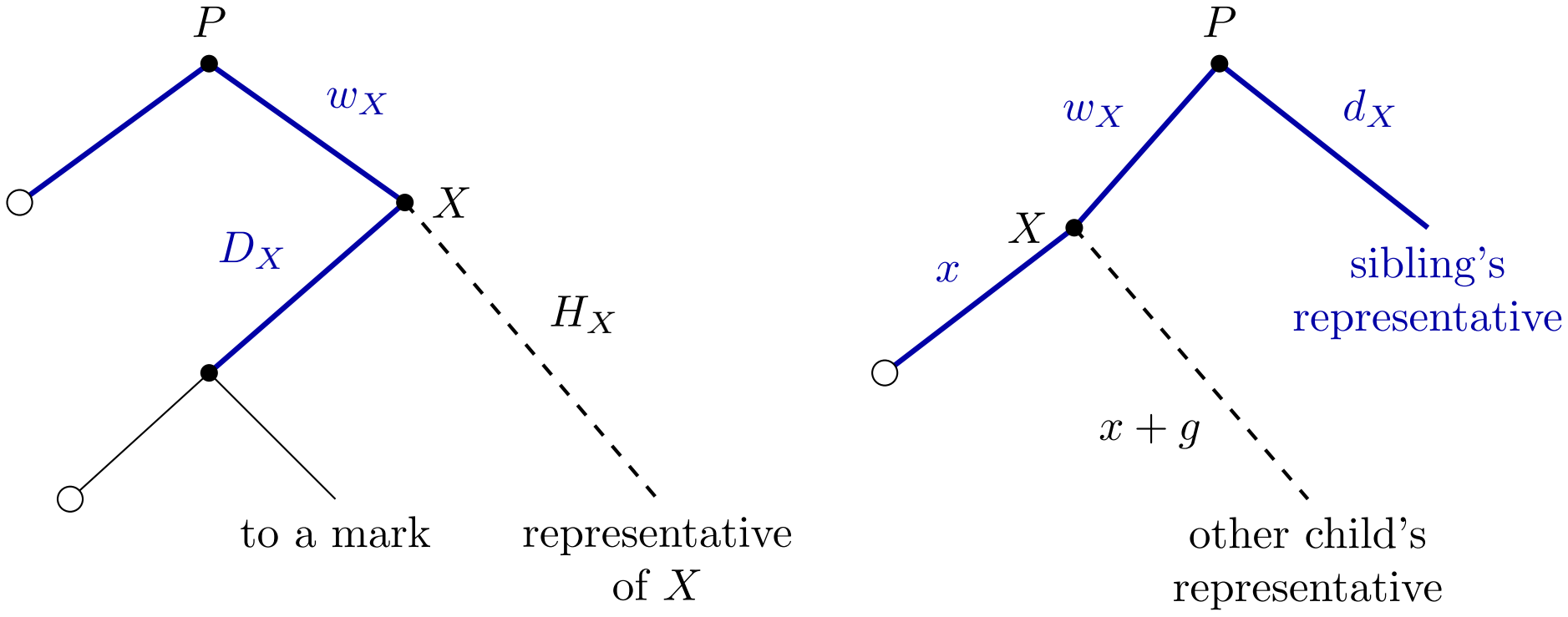
\begin{figure}[ht]
    \centering
    \begin{tikzpicture}[x=1cm,y=1cm,font=\small,
        fork/.style={circle,fill,inner sep=1.4pt},
        unmarked/.style={circle,draw,fill=white,inner sep=2pt},
        route/.style={very thick,blue!65!black},
        omit/.style={thick,dashed}]
        \coordinate (p) at (0,2.45);
        \coordinate (f) at (-1.5,1.35);
        \coordinate (x) at (1.55,1.35);
        \coordinate (d) at (0,0);
        \coordinate (t) at (-1.1,-1);
        \draw[route] (f)--(p)--node[above right]{$w_X$}(x)
            --node[above left]{$D_X$}(d);
        \draw (t)--(d)--(1,-1) node[below]{to a mark};
        \draw[omit] (x)--node[above right]{$H_X$}(3.55,-1)
            node[below,align=center]{representative\\of $X$};
        \node[fork,label=above:$P$] at (p) {};
        \node[fork,label=right:$X$] at (x) {};
        \node[fork] at (d) {};
        \node[unmarked] at (f) {};
        \node[unmarked] at (t) {};
        \begin{scope}[shift={(8,0)}]
            \coordinate (a) at (0,2.45);
            \coordinate (b) at (-1.15,1.15);
            \coordinate (c) at (-2.65,0);
            \draw[route] (c)--node[above left]{$x$}(b)
                --node[above left]{$w_X$}(a)
                --node[above right]{$d_X$}(1.65,1.15)
                node[below,align=center]{sibling's\\representative};
            \draw[omit] (b)--node[pos=.62,below left]{$x+g$}(.7,-1)
                node[below,align=center]{other child's\\representative};
            \node[fork,label=above:$P$] at (a) {};
            \node[fork,label=left:$X$] at (b) {};
            \node[unmarked] at (c) {};
        \end{scope}
    \end{tikzpicture}
    \caption{Two ways to shorten a descent. Open circles denote unmarked terminals.
    Each segment may represent a path. On the left, the blue path from the twig of $P$
    stops at a fork in $X$, replacing length $H_X$ by $D_X$.
    On the right, the blue path from the twig of $X$ turns toward its sibling,
    replacing length $x+g$ by $w_X+d_X$.}
    \label{fig:stop}
\end{figure}

Suppose a branch $P$ has a twig and an internal branch $X$ as its two children.
Suppose also that the twig of $P$ and the chosen twig in $X$ both end at unmarked
terminals, and that $P$ contains a mark. Then the mark lies in $X$.
The path from the chosen twig to a mark must pass through the chosen fork.
Thus the descent from $P$ can stop at that fork, as shown in~\Cref{fig:stop} (left).
We can replace a path of length $w_X+H_X$ by one of length $w_X+D_X$ whenever this is shorter.

The event that both terminals are unmarked has late mass at least $\delta$.
Excluding the event that $P$ is entirely unmarked leaves mass at least $\delta-I_P$.
On a subset of late mass exactly $(\delta-I_P)_+$, we \emph{reserve the descent from $P$}
for this shortcut. A reserved descent cannot be changed again.
If necessary, we take a fraction of the event using an independent coin.
The coin affects only the comparison forest.
The resulting saving in~\eqref{stop:late-cost} is
\begin{equation}\label{stop:short}
    S_P=(\delta-I_P)_+(H_X-D_X)_+ .
\end{equation}
Set $S_P=0$ if $P$ does not have one twig and one internal child.

\paragraph{Turning toward a sibling.}
Suppose the nearer child of $X$ is a twig and the farther child is internal.
If $x+g$ is large, the descent from $X$ may be more expensive than going up
the stem and then down into the sibling of $X$.
Write $G_X=g$ in this configuration and $G_X=0$ otherwise.
The second reduction in~\Cref{stop:reductions} gives $x+G_X\le Kx$.
Let $d_X$ be the distance from the top of $X$ to the representative of its sibling.
If the top is the outlet, set $d_X=b$ to allow for the fee.

When the twig's terminal is unmarked and both $X$ and its sibling contain marks,
the change in~\Cref{fig:stop} (right) saves
\[
    (x+G_X)-(w_X+d_X)=G_X-2w_X-(d_X-t_X).
\]
We ignore any gain from $d_X<t_X$. The next lemma shows how much of the
remaining saving we can obtain while keeping all the reserved stops.
We choose the coefficient $\beta$ in~\Cref{stop:balance}.

\begin{lemma}\label{stop:turn}
    For any $0\le\beta\le7\delta/5$, in addition to~\eqref{stop:short}
    we can reduce the total late charge by at least
    \[
        \sum_{X\text{ internal}}\beta\Delta_X,\qquad
        \Delta_X=\bigl(G_X-2w_X-(d_X-t_X)_+\bigr)_+ .
    \]
\end{lemma}
\begin{proof}
    We first select branches at which to seek a saving.
    A selected branch $X$ can save either by turning upwards itself
    or by shortening its parent's descent. We decide between these options
    from the top down and then verify connectivity from the bottom up.

    \smallskip
    \noindent\emph{Selecting branches.}
    Consider $X$ with $\Delta_X>0$. Its nearer child is a twig.
    When the twig's terminal is unmarked and $X$ contains a mark, the descent
    from $X$ has length $x+G_X$. This event has late mass $s-I_X$.
    On this event, select $X$ unless its descent is reserved.
    If $X$ has a parent $P$, we also exclude outcomes in which the descent from $P$ is reserved.
    If $P$ has two internal children, its descent cannot be reserved.
    In that case use an independent fair coin to allow only one of the two children to be selected.

    Each reservation excludes mass at most $\delta$. Thus by~\eqref{stop:mass}
    the late mass on which $X$ is selected is at least
    \[
        \min\left\{s-\frac{2}{35}-2\delta,\
                   \frac{s-2/35-\delta}{2}\right\}
        >\frac{12}{5}\cdot\frac{7\delta}{5}\ge (K-1)\beta .
    \]

    \noindent\emph{Choosing the paths.}
    Process the selected branches from the outlet downwards.
    If the top of $X$ is the outlet, turn up to the outlet, allowing for the fee.
    If the sibling of $X$ contains a mark, turn up and go to the sibling's representative.
    Either change saves at least $\Delta_X$.
    If the sibling is entirely unmarked, consider what happened at $P$.
    \begin{itemize}
        \item If $P$ turns upwards, turn up at $X$ as well.
        We need only the stem of $X$ to join the ascending path at the fork of $P$.
        This also saves at least $\Delta_X$.
        \item Otherwise $P$ has a descent into $X$, with no reservation.
        Its destination is the representative of $X$, namely the unmarked terminal
        on its nearer twig. Leave the descent from $X$ in place for now and stop
        the descent from $P$ at the fork of $X$. This saves the length $x$ of the twig.
    \end{itemize}
    Each descent is shortened at most once. In the last case the parent did not turn,
    and only its unique child containing a mark can shorten the parent's descent.

    \noindent\emph{Connectivity.}
    Consider a branch containing a mark. After all changes, every unmarked
    terminal in the branch must reach a mark inside it or, if the branch turns
    upwards, the fork of the branch. We verify this from the leaves up.
    If both children contain marks, at most one turns upwards, so it can use
    the other child's representative to reach a mark.
    If only one child contains a mark, that child can turn upwards only if
    its parent turns upwards too. Its stem then joins the two forks.
    Otherwise the child containing a mark connects all its unmarked terminals
    to marks internally. In particular, any fork incident to an unmarked terminal's
    twig is connected to a mark, since the terminal's path must use that fork.
    Thus a descent into this child can end at its representative or at any such fork.
    Reserving the descent from $P$ into $X$ prevents turns at both $P$ and $X$.
    This justifies the reserved stops even when several are nested.
    A turn at the topmost branch reaches the outlet.

    Finally, $\Delta_X\le G_X\le(K-1)x$, so each selection saves at least
    $\min\{x,\Delta_X\}\ge\Delta_X/(K-1)$.
    Multiplying by the late mass of selections and summing proves the lemma.
\end{proof}

\paragraph{Charging the difference in distances.}
To use the lemma at each fork, we first subtract $\beta(G_X-2w_X)_+$ at $X$.
This can overstate the saving by at most $\beta(d_X-t_X)_+$.
At the outlet $d_X=b\le t_X$. At a fork with children $i,j$,
only $i$ can have a positive difference, and $d_i-t_i=t_j-t_i=g$.
Thus it suffices to add back $\beta g$ at that fork if $i$ is internal.
Our final late charge at an internal branch is therefore
\begin{equation}\label{stop:late-charge}
    \mathcal L_X=R_X-S_X-\beta(G_X-2w_X)_+
        +\begin{cases}
            \beta g & \text{if $i$ is internal},\\
            0 & \text{if $i$ is a twig}.
        \end{cases}
\end{equation}
On a twig put $\mathcal L_X=st_X$.
The sum of these charges bounds the late cost, apart from the outlet fee
when the whole tree is unmarked.

\subsection{Combining the two time intervals}\label{stop:balance}

Give each edge a budget of $1+\gamma$ times its length.
Let $\Pi_X$ be the amount that branch $X$ must pass to its parent after covering
its early and late charges. The earlier potential $\Psi_X$ accounts for closing
a branch at a fixed $p$ and is already included in the early charge.

For an internal branch $X$, our goal is
\begin{equation}\label{stop:budget}
    \mathcal E_X+\mathcal L_X+\Pi_X
    \le (1+\gamma)w_X+\Pi_i+\Pi_j .
\end{equation}
In words, the budget for the stem and the amounts from the two children
must cover the charges at the fork and the amount passed on to the parent.
On a twig, the right-hand side is just $(1+\gamma)t_X$.
When we sum these inequalities, the only $\Pi_X$ left is the one at the outlet.
We use it there to cover the fee from~\Cref{stop:reductions}.

\paragraph{Choosing the amount to pass on.}
For a twig the two charges sum to $(h+L+s)t_X=(1+L)t_X$,
leaving $(\gamma-L)t_X$. Since $I_X=s$ on a twig, we can write this as
$(m+I_X)t_X$, where $m=\gamma-s-L$.
For an internal branch we use the same coefficient on $t_X+r_X$.
This choice cancels the part of the two descents in~\eqref{stop:late-cost}
that comes from their common distance $x$.

Two more terms account for the shape of the branch.
A reserved stop in $X$ saves $(H_X-D_X)_+$, falling short of $H_X$
by at most $D_X$ on an event of late mass at most $\delta$.
Also, the early bound in~\Cref{stop:early-cost} includes a loss proportional
to $\min\{M_i,M_j\}$. To cover it we count the part $M_X=\min\{w_X,r_X\}$
of the stem twice.
With a coefficient $C$ to be chosen below, set for each internal branch $X$
\begin{equation}\label{stop:price}
    \Pi_X=(m+I_X)(t_X+r_X)+CU_X+\delta D_X,\qquad
    U_X=w_X+M_X .
\end{equation}
On a twig set $U_X=D_X=0$, so the twig inequality holds with equality.

\paragraph{The margin at a fork.}
We call the right-hand side of~\eqref{stop:budget} minus its left-hand side
the \emph{margin}. To bound it from below we substitute~\eqref{stop:early-bound}
and~\eqref{stop:late-charge}. Recall that $t_i=x$, $t_j=x+g$,
$N=r_i+r_j$ and $v=\max\{r_i,r_j\}$. Write
\[
    \nu=1+s+L-B,\qquad a=2s-\gamma,\qquad G=G_X.
\]
For now take $w=z$, so that $t_X+r_X=2x$ and $U_X=\min\{x,2z\}$.
We collect the terms in three steps.

\begin{enumerate}
    \item \emph{Stem and residual lengths.}
    The stem budget minus $Bz$ is $(1+\gamma-B)z=(m+\nu)z$.
    The part of $\Pi_i+\Pi_j-\Pi_X$ with coefficient $m$ is
    \[
        m\bigl((t_i+r_i)+(t_j+r_j)-(t_X+r_X)\bigr)=m(g+N).
    \]

    \item \emph{Late masses.}
    The child terms $I_it_i+I_jt_j$ minus $I_X(t_X+r_X)$ contribute
    $(I_i+I_j-2I_X)x+I_jg$.
    Subtracting the cost $R_X$ in~\eqref{stop:late-cost} cancels the term in $x$,
    leaving $(I_j+I_X-I_i)g-I_Xz$.
    Combining the last term with the child residuals and the saving
    $I_X(z-N)_+$ from~\eqref{stop:early-bound} gives
    \[
        I_i r_i+I_j r_j-I_Xz+I_X(z-N)_+
        =(I_i-I_X)r_i+(I_j-I_X)r_j+I_X(N-z)_+ .
    \]
    We may drop the first two terms, since $I_i,I_j\ge I_X$.
    Indeed, when $X$ is entirely unmarked, so are both its children.

    \item \emph{The difference $g$ between the two distances.}
    Including the saving $Lg$ from~\eqref{stop:early-bound} and using $m+L=\gamma-s$,
    the coefficient of $g$ before the correction in~\eqref{stop:late-charge} is
    \[
        \gamma-s+I_j+I_X-I_i .
    \]
    If $i$ is internal, this is at least $\gamma-s-2/35>7\delta/5$ by~\eqref{stop:mass}.
    This covers the correction $\beta g$. If both children are twigs, $I_i=I_j$
    and the coefficient is positive. Only the case of a nearer twig and a farther
    internal child can cost us anything. In this case $g=G$, $I_i=s$ and
    $I_j\ge I_X$, so the coefficient is at least $2I_X-a$.
\end{enumerate}

Putting these estimates together, it suffices to prove that
\begin{equation}\label{stop:margin}
    \begin{aligned}
        0\le{}&(m+\nu)z+mN+C(U_i+U_j-U_X)+\delta(D_i+D_j-D_X)\\
        &+I_X\bigl(2G+(N-z)_+\bigr)+S_X-aG+\beta(G-2z)_+\\
        &+(\tau-\delta)(z-N)_++L(v-x)_+-E\min\{M_i,M_j\}.
    \end{aligned}
\end{equation}

If $w>z$, then $z=x$ and $r_X=M_X=0$.
Each unit of stem beyond $z$ adds $h+L$ to the early bound, $I_X$ to $R_X$,
and $m+I_X$ to the first term of $\Pi_X$. The remaining budget per unit is
\[
    1+\gamma-(h+L)-I_X-(m+I_X)=2(s-I_X).
\]
This covers the increase $C$ in $CU_X$ and the loss of at most $2\beta$ in the
saving from turning upwards, by~\eqref{stop:mass} and the bounds on $C,\beta$ below.
It is therefore enough to check~\eqref{stop:margin} with $w=z$.

\paragraph{Determining the coefficients.}
Two configurations explain our choices of $C$, $\beta$ and $\gamma$.
We verify~\eqref{stop:margin} for all configurations in~\Cref{stop:check}.

First suppose both children are internal, with equal distances $x$ and
stems of length zero. Then $N=2x$ and $U_i=U_j=0$.
Ignoring nonnegative contributions from $I_X$ and the stopping distances,
we need
\[
    C\min\{x,2z\}\le (m+\nu)z+2mx.
\]
The left-hand side stops increasing at $z=x/2$.
Taking equality there gives
\begin{equation}\label{stop:balance-one}
    2C=\nu+5m .
\end{equation}

Now suppose a twig at distance $x=2z$ meets an internal child $j$
at distance $x+G=4z$ with $r_j=z$.
Since $t_j=H_j+w_j$ and $r_j=H_j-w_j$, we have $w_j=3z/2$ and $H_j=5z/2$.
Thus $U_j-U_X=5z/2-2z=z/2$.
We show below that the stopping distance, the reserved saving and the term
in $I_X$ together contribute at least $\delta H_j$ in this case.
Setting the resulting lower bound on the margin equal to zero gives
\begin{equation}\label{stop:balance-two}
    2a=\nu+2m+\frac C2+\frac{5\delta}{2}.
\end{equation}
If we increase $G$ further while keeping $r_j$ fixed, both $w_j$ and $H_j$
increase by half a unit per unit of $G$. This supplies $(C+\delta)/2$
toward the cost $a$ per unit. We choose $\beta$ to cover the difference.
Solving~\eqref{stop:balance-one} and~\eqref{stop:balance-two} using $a=s-L-m$ gives
\[
    m=\frac{8(s-L)-5\nu-10\delta}{21},\qquad
    \gamma=s+L+m,\qquad C=\frac{\nu+5m}{2},\qquad
    \beta=a-\frac{C+\delta}{2}.
\]
For $s=4/25$, these identities give the value of $\gamma$ defined just before~\Cref{stop:tree}.
We chose this split so that the remaining inequalities have slack.
For reference, direct substitution gives
\begin{equation}\label{stop:checks}
    \begin{gathered}
        \frac{\delta}{5}<m<\frac{\delta}{4},\qquad
        \frac{13\delta}{10}<C<\frac{4\delta}{3},\qquad
        \frac{4\delta}{3}<\beta<\frac{7\delta}{5},\\
        L>9\delta,\qquad \tau>5\delta,\qquad E<\frac{16\delta}{5}.
    \end{gathered}
\end{equation}
In particular, $\beta$ is in the range required by~\Cref{stop:turn}.

\subsection{Checking the inequality at a fork}\label{stop:check}

We verify~\eqref{stop:margin} according to the number of internal children.
Recall that $w=z\le x$ in this calculation, so $U_X=\min\{x,2z\}$.
We will often use $m+\nu=2C-4m$ from~\eqref{stop:balance-one}.

\paragraph{Two twigs.}
Here $G=N=0$, and all stopping distances vanish.
Using $U_X\le2z$, the right-hand side of~\eqref{stop:margin} is at least
\[
    (m+\nu+\tau-\delta-2C)z=(\tau-\delta-4m)z\ge0
\]
by~\eqref{stop:checks}.

\paragraph{Two internal children.}
Here $G=0$. The nearest fork incident to a twig lies in one of the two children,
so $D_X=\min\{w_i+D_i,w_j+D_j\}$ and
$D_i+D_j-D_X\ge-\min\{w_i,w_j\}$.
We also have
\[
    (m+\nu)z-C\min\{x,2z\}\ge-2mx,
    \qquad N\ge 2x-2(w_i+w_j).
\]
The first expression is minimized at $z=x/2$ by~\eqref{stop:balance-one}.
The second inequality follows from $r_i=(t_i-2w_i)_+$ and the analogous formula for $j$.
Thus the term $mN$ offsets $2mx$ up to a loss of $2m(w_i+w_j)$.

Write $W=\min\{w_i,w_j\}$ and $R=\min\{M_i,M_j\}$, so $R\le W$.
Dropping nonnegative terms in~\eqref{stop:margin}, we obtain the lower bound
\begin{align*}
    &(C-2m)(w_i+w_j)+C(M_i+M_j)-\delta W-ER\\
    &\qquad\ge \bigl(2(C-2m)-\delta\bigr)(W-R)
             +\bigl(4(C-m)-\delta-E\bigr)R\ge0 ,
\end{align*}
where both coefficients are nonnegative by~\eqref{stop:checks}.

\paragraph{One internal child.}
This is the only case in which the difference in distances can hurt us.
Call the internal child $Y$ and write $V=r_Y$. We have $N=v=V$ and $D_X=0$.
The distance $t_Y$ is $x+G$ even when the twig is farther, since then $G=0$.
We first combine the savings from stopping with the terms in $I_X$.
We will then reduce the resulting inequality to two choices of $G$.

\smallskip
\noindent\emph{Combining the savings.}
To express the contribution of $Y$ in terms of $x,G,V$, put
\[
    u=\frac{x+G-V}{2},\qquad H=u+V .
\]
If $w_Y\le H_Y$, then $w_Y=u$ and $H_Y=H$.
If $w_Y>H_Y$, then $V=0$ and $u=H=(w_Y+H_Y)/2$.
In either case $w_Y-u=H-H_Y\ge0$.
Writing $\lambda=(\delta-I_X)_+$, we have
\begin{align*}
    \delta D_Y+S_X
        &=\delta D_Y+\lambda(H_Y-D_Y)_+\ge\lambda H_Y,\\
    CU_Y&=C\bigl(w_Y+\min\{w_Y,V\}\bigr)
        \ge C\bigl(u+\min\{u,V\}\bigr)+C(H-H_Y).
\end{align*}
Since $C\ge\delta\ge\lambda$, the last term lets us replace $\lambda H_Y$
by $\lambda H$ in the sum. Now $\lambda+I_X\ge\delta$, so
\[
    \lambda H+I_X\bigl(2G+(V-z)_+\bigr)
    \ge\delta\min\{H,2G+(V-z)_+\}.
\]
In particular this gives the full $\delta H$ in the configuration
used to derive~\eqref{stop:balance-two}.

Substituting into~\eqref{stop:margin}, it remains to show
\begin{equation}\label{stop:descent}
    \begin{aligned}
        0\le{}&(m+\nu)z+mV-C\min\{x,2z\}-aG+\beta(G-2z)_+\\
              &+C\bigl(u+\min\{u,V\}\bigr)+\delta\min\{H,2G+(V-z)_+\}\\
              &+(\tau-\delta)(z-V)_++L(V-x)_+ .
    \end{aligned}
\end{equation}

\noindent\emph{Restricting the ranges.}
It suffices to verify~\eqref{stop:descent} when $z\le V\le x$ and $0\le G\le2z$.
To see this, make the following changes in order, holding the other variables fixed.
Each change can only decrease the right-hand side.
\begin{enumerate}
    \item If $z>V$, reduce $z$ to $V$. The second line is unchanged.
    The first line can increase by at most $2C+2\beta-m-\nu=4m+2\beta$
    per unit, while the third decreases by $\tau-\delta\ge 4m+2\beta$.
    \item If $V>x$, reduce $V$ to $x$. The first line decreases.
    In the second line $u$ increases by half a unit per unit of decrease in $V$,
    while $H$ and $2G+(V-z)_+$ decrease.
    Thus the second line can increase by at most $C$ per unit, covered by $L$
    in the third line.
    \item If $G>2z$, reduce $G$ to $2z$. The first line increases by $a-\beta$
    per unit. In the second line $u$ decreases by half a unit and $\min\{u,V\}$
    cannot increase. Both arguments of the other minimum decrease by at least
    half a unit. Thus the second line decreases by at least $(C+\delta)/2=a-\beta$
    per unit.
\end{enumerate}
The coefficient comparisons follow from~\eqref{stop:checks}.

\noindent\emph{Checking the two endpoints.}
In the remaining range the third line of~\eqref{stop:descent} vanishes
and the first is affine in $G$. The second is concave in $G$, since each
minimum is the minimum of two affine functions. It suffices to check $G=0$ and $G=2z$.

Split the residual length of $X$ at $V$ by writing
\[
    b_1=V-z,\qquad b_2=x-V,\qquad M=\min\{z,b_1+b_2\}.
\]
Thus $x-z=b_1+b_2$, $U_X=z+M$ and $u=(G+b_2)/2$.
We claim that at both endpoints the second line of~\eqref{stop:descent} is at least
\begin{equation}\label{stop:shared}
    (C+\delta)G+\delta b_1+\frac{C+\delta}{2}\min\{b_2,z\}.
\end{equation}
\begin{itemize}
    \item At $G=0$, we have $u=b_2/2$, so $u+\min\{u,V\}\ge\min\{b_2,z\}$
    since $V\ge z$. The other minimum equals $b_1$.
    This gives~\eqref{stop:shared} because $C\ge(C+\delta)/2$.
    \item At $G=2z$, we have $u=z+b_2/2$. Hence $u+\min\{u,V\}\ge2z+b_2/2$
    and the other minimum equals $2z+b_1+\min\{b_2/2,2z\}$.
    Both $b_2/2$ and $\min\{b_2/2,2z\}$ are at least $\min\{b_2,z\}/2$,
    giving~\eqref{stop:shared}.
\end{itemize}

Since $m+\delta\ge(C+\delta)/2$ and $M\le b_1+\min\{b_2,z\}$,
adding $mb_1$ from the first line to~\eqref{stop:shared} gives at least
$(C+\delta)G+(C+\delta)M/2$.
The remaining lower bound on the right-hand side of~\eqref{stop:descent} is
\begin{align*}
    &(\nu+2m-C)z-(a-C-\delta)G-\frac{C-\delta}{2}M\\
    &\qquad=(a-C-\delta)(2z-G)+\frac{C-\delta}{2}(z-M)\ge0 .
\end{align*}
The equality uses~\eqref{stop:balance-two}. Both terms are nonnegative since
$a=\beta+(C+\delta)/2\ge C+\delta$ and $C\ge\delta$ by~\eqref{stop:checks}.
This proves~\eqref{stop:descent} and completes the verification of~\eqref{stop:budget}.

\subsection{Accounting for the outlet fee}\label{stop:outlet}

\begin{proof}[Proof of~\Cref{stop:tree}]
    We finish the induction from~\Cref{stop:reductions}.
    Let $X$ be the branch ending at the outlet. Sum~\eqref{stop:budget}
    over all internal branches and include the corresponding twig inequalities.
    Each amount passed up from a child cancels with the amount received by its parent.
    The early charges telescope as well, giving
    \[
        \int_s^1\frac{\EE[O_X]}p\,dp+\sum_{Y\text{ a branch}}\mathcal L_Y
        +\underbrace{\Pi_X+\int_s^1\Psi_X\,dp}_{\text{available for the outlet fee}}
        \le (1+\gamma)c(T).
    \]
    It remains to cover the costs at the outlet omitted from the first two terms.
    Write $t=t_X$ and $r_*=r_X$, and recall that $t\ge Kb$.

    \smallskip
    \noindent\emph{Late times.}
    If $X$ turns upwards, the cost of reaching the outlet in~\Cref{stop:turn}
    already includes the fee, since we took $d_X=b$.
    The only other way to use the outlet is when $X$ is entirely unmarked.
    The extra cost is then at most $I_Xb$ after integration.
    The term $I_Xt$ in $\Pi_X$ covers this amount.

    \smallskip
    \noindent\emph{Early times.}
    If the exterior terminal is unmarked, there is no fee.
    If it is marked, we may pay $b$ to use the open forest.
    When the representative of $X$ is also marked, we can instead close
    the branch for at most $Y_X$ extra. Thus the extra cost is at most
    \[
        \begin{cases}
            0 & \text{if the exterior terminal is unmarked},\\
            b & \text{if only the exterior terminal is marked},\\
            \min\{b,Y_X\} & \text{if both terminals are marked}.
        \end{cases}
    \]
    Write $p_0$ for the probability of the second case.
    Since both terminals are unmarked with probability at least $p^2$,
    we have $p_0\le p-p^2=pq$. The third case has probability $q-p_0$.

    For $0<y<b$, the events that both terminals are marked and that $Y_X\le y$
    are both decreasing in the indicators of clocks that have not rung.
    By the association argument in~\Cref{stop:early}, the probability that the
    extra cost exceeds $y$ is at most
    \[
        p_0+(q-p_0)\Pr[Y_X>y]\le pq+q^2\Pr[Y_X>y].
    \]
    Divide by $p$ and integrate in $y$ and $p$.
    The first term costs $b\int_s^1q\,dp=bh^2/2$.
    The second is covered by $(q^2/p)\EE[Y_X]$ in~\eqref{stop:early-price}.
    For $b<y<r_*$ we still have $\Pr[Y_X>y]\ge p$.
    Thus this term leaves at least
    $(r_*-b)_+\int_s^1q^2\,dp=(r_*-b)_+h^3/3$.

    \noindent\emph{The remaining balance.}
    The terms $mt$ in $\Pi_X$ and $q^3t-pq^2r_*$ in $\Psi_X$ together give
    $(m+L)t-\tau r_*=(\gamma-s)t-\tau r_*$ after integration.
    Dropping the other nonnegative terms, the amount left after paying the fee
    is at least
    \begin{align*}
        &(\gamma-s)t-\tau r_*+\frac{h^3}{3}(r_*-b)_+-\frac{h^2}{2}b\\
        &\qquad=(\gamma-s)(t-Kb)+\tau(b-r_*)_++L(r_*-b)_+\ge0 .
    \end{align*}
    Here we used $\tau+L=h^3/3$ and $(\gamma-s)K=h^2/2+\tau$.
    This explains the distance condition in the induction hypothesis.
    Restoring the removed twigs and reattaching the detached branches proves
    the strengthened bound. Taking $b=0$ gives the proposition.
\end{proof}

\begin{proof}[Proof of~\Cref{lem:bounded}]
    We may assume $0<\eta\le1$, since for larger $\eta$ we can use $\eta=1$.
    Set $\alpha=1+\gamma$. For each group $J$ of positive weight,
    apply~\Cref{stop:tree} to its minimum Steiner tree $T$ with outlet $r$.
    By the comparison in~\Cref{stop:comparison},
    \[
        \int_0^\infty P(t)\,dt
        \le\int_0^1 Q_T(p)\,\frac{dp}{p}
        \le\alpha c_J .
    \]
    Summing the expected charges in~\Cref{prop:group-charge} and applying~\Cref{lem:lp-bound} gives
    \[
        \EE[\alg]\le\alpha\sum_{J\in\mathcal J}x_Jc_J
        \le\alpha(1+2\rho/\ell)\opt\le(\alpha+\eta)\opt ,
    \]
    since $\ell=\ceil{3\rho/\eta}$ and $\alpha<3/2$.
    By~\Cref{lem:rounding}, the deterministic algorithm returns a tree of cost at most
    $(\alpha+\eta)\opt \le (1.287488+\eta)\opt$.
    For fixed $\rho$ and $\eta$, $\ell$ is constant, so the algorithm runs in polynomial time.
\end{proof}

    \clearpage
\section{A lower bound on the cost of the returned tree}\label{app:comb}

We show a lower bound of $607/480 - \eps \approx 1.264$ on the approximation factor of our algorithm.
The following lower bound holds even if we choose the best order of the
groups and return the cheapest tree in the union of the purchases.
We note that this does not imply an improved NP-hardness bound for the Steiner tree problem.

\begin{theorem}\label{thm:comb}
    For every $\eps>0$ and every sufficiently small $\eta>0$,
    there is a Steiner tree instance with positive rational edge costs and $\rho=1$
    on which every tree returned by~\Cref{alg:bounded} costs at least
    \[
        \left(\frac{607}{480}-\eps\right)\opt .
    \]
    This holds simultaneously for every root, every optimal solution of~\Cref{eq:group-lp},
    every order of its positive-weight groups, and every choice of minimum-cost purchases.
    In particular, it holds for the deterministic algorithm of~\Cref{sec:derandomization}.
\end{theorem}

\paragraph{Proof idea.}
A \emph{comb} consists of a path with an edge from each path vertex to a terminal.
Buying a whole comb costs about four per terminal.
If only a few widely spaced terminals are still unmarked, connecting them can
cost nearly seven each.

We give the terminals two covers by combs. The \emph{partition lines} give
disjoint combs that we can join cheaply to obtain a Steiner tree.
The \emph{ordinary lines} give overlapping combs. Their arms are slightly
cheaper, so the LP favors them. We use several copies of this construction
so that we can ignore the one containing the root.

In each remaining copy, the LP forces the algorithm to use ordinary lines.
We show that apart from edges to the root, each local purchase stays on its
own comb. Each connected piece on that comb meets at most one previously
marked terminal, so it cannot join two earlier components.
This lets us recover the cost of the local purchases from the edges of
the returned tree. Finally, we arrange the overlaps so that every order
leaves enough scattered terminals to give the stated bound.

\subsection{The construction}\label{sec:comb-construction}

\paragraph{Points and lines.}
Let $D$ be a positive multiple of five. Start with $L$ points and $L$ ordered
lists of points, called \emph{lines}. Each line contains $D$ distinct points,
each point lies on $D$ lines, and two distinct lines share at most one point.
We choose the lists in~\Cref{sec:comb-orders}.

Arrange $D$ disjoint copies of this system in a $D$-by-$L$ array of points.
Each row, called a \emph{layer}, has its own $L$ ordinary lines.
The $D$ copies of each point form a column. Add each column as a partition
line, ordered from top to bottom. These $L$ lines partition the $DL$ points,
and any two lines still share at most one point.

\paragraph{From lines to combs.}
Write $h=2\ell-2$ for the maximum group size in~\Cref{eq:group-lp}.
Our instance has $\rho=1$, so $\ell=\ceil{3/\eta}$. Set
\[
    g=\floor{h/D},\qquad h_0=gD .
\]
For sufficiently small $\eta$, we have $h\ge 2D$, so $h_0\le h<3h_0/2$.
Replace each point $u$ by $g$ terminals $u_1,\ldots,u_g$.
We use the same terminals on every line containing $u$.
Thus each line contains $h_0$ terminals, and two intersecting lines share
all $g$ terminals of their common point.

Give each line a private path on $h_0$ new vertices with edges of cost one.
Join each path vertex to a distinct terminal of the line by an edge called an \emph{arm}.
Each arm costs $3$ on an ordinary line and $3+\delta$ on a partition line,
where $0<\delta<1$ is rational.

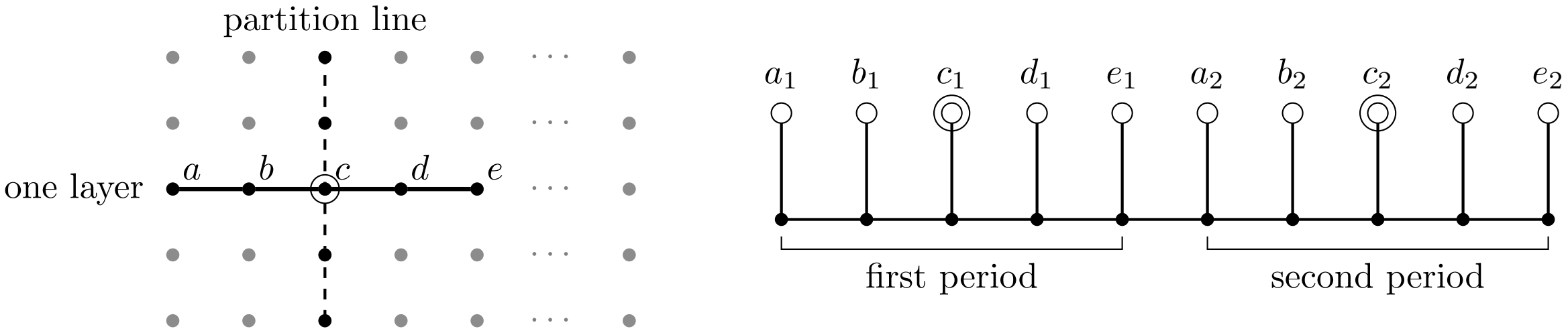
\begin{figure}[ht]
    \centering
    \begin{tikzpicture}[font=\small,
        pt/.style={circle,fill=black,inner sep=1.3pt},
        term/.style={circle,draw,fill=white,inner sep=2pt}]
        \begin{scope}[x=.75cm,y=.65cm]
            \draw[very thick] (0,2)--(4,2);
            \draw[thick,dashed] (2,0)--(2,4);
            \foreach \y in {0,...,4}{
                \foreach \x in {0,...,4,6} \node[pt,fill=black!45] at (\x,\y) {};
                \node[gray] at (5,\y) {$\cdots$};
                \node[pt] at (2,\y) {};
            }
            \node[left] at (-.2,2) {one layer};
            \node[above] at (2,4.1) {partition line};
            \foreach \x/\u in {0/a,1/b,2/c,3/d,4/e}{
                \node[pt] at (\x,2) {};
                \node[above right,inner sep=2.5pt] at (\x,2) {$\u$};
            }
            \draw (2,2) circle[radius=4pt];
        \end{scope}
        \begin{scope}[shift={(6cm,1cm)},x=.84cm,y=1.05cm]
            \draw[thick] (0,0)--(9,0);
            \foreach \i/\u in {0/a_1,1/b_1,2/c_1,3/d_1,4/e_1,5/a_2,6/b_2,7/c_2,8/d_2,9/e_2}{
                \draw[thick] (\i,0)--(\i,1);
                \node[pt] at (\i,0) {};
                \node[term,label=above:{$\u$}] at (\i,1) {};
            }
            \foreach \i in {2,7} \draw (\i,1) circle[radius=5pt];
            \draw[thin] (0,-.16)--(0,-.28)--(4,-.28)--(4,-.16)
                        (5,-.16)--(5,-.28)--(9,-.28)--(9,-.16);
            \node[below] at (2,-.28) {first period};
            \node[below] at (7,-.28) {second period};
        \end{scope}
    \end{tikzpicture}
    \caption{One ordinary line (solid) and one partition line (dashed) for $D=5$ and $g=2$.
    The two lines share the point $c$. Its terminals $c_1,c_2$ lie five positions apart
    on the ordinary comb shown on the right.}
    \label{fig:comb-construction}
\end{figure}

To order the arms, divide each line into consecutive blocks of five points.
For a block $(a,b,c,d,e)$, place the arms in the order
\[
    \underbrace{a_1,b_1,c_1,d_1,e_1}_{\text{first period}},\
    \underbrace{a_2,b_2,c_2,d_2,e_2}_{\text{second period}},\
    \ldots,\
    \underbrace{a_g,b_g,c_g,d_g,e_g}_{\text{last period}} .
\]
We call these $g$ consecutive periods a \emph{packet}.
As illustrated in~\Cref{fig:comb-construction}, the arms of two terminals
of the same point are at least five path edges apart on every comb containing
them. This spacing will rule out shortcuts through other combs.

\paragraph{Copies and edge costs.}
Call the graph of all these combs a \emph{copy}. It contains $N=DgL=h_0L$ terminals.
Take $m\ge2$ disjoint copies. Set $A=7-\delta$, add an edge of cost $A$ between
every pair of vertices, and take the metric closure to obtain $G$.
Thus every edge of cost less than $A$ represents a path of the same cost
along comb edges in one copy. Vertices in different copies, or in different
components of the same copy, are at distance $A$.

Any path of comb edges between distinct terminals uses at least two arms
and one path edge, so it costs at least seven. Hence every edge of $G[R]$ costs
$A$, giving $c_{\min}=c_{\max}=A$ and $\rho=1$.
The cost cap in~\Cref{lem:cost-cap} leaves all costs unchanged.
For every shift in~\Cref{sec:scales}, the only subproblem comes from the
interval containing $A$. At its lower threshold all clusters are singletons,
so this subproblem is the original instance.

The $mL$ partition combs span all terminals. Joining them by $mL-1$ terminal
edges gives
\begin{equation}\label{eq:comb-opt}
    \begin{aligned}
        \opt &\le mL\big((3+\delta)h_0+h_0-1\big)+(mL-1)A\\
             &\le mN\left(4+\delta+\frac{A-1}{h_0}\right).
    \end{aligned}
\end{equation}

\subsection{Which lines the algorithm must use}\label{sec:comb-support}

Fix the root $r$ and number the copies so that $r$ belongs to copy $1$.
We first show that we can solve the LP separately in each copy.
We will then characterize the groups of positive weight in copies $2,\ldots,m$.

\paragraph{Separating the copies.}
Let $U_i$ be the set of terminals in copy $i$ other than $r$.
The \emph{local graph} for copy $i$ consists of its combs, the root $r$,
and an edge of cost $A$ from $r$ to each terminal in $U_i$.
We call these edges \emph{spokes}. In copy $1$, the root also retains its arms.

Write $J_i=J\cap U_i$ and $Y_i=Y\cap U_i$.
A \emph{local purchase} in copy $i$ connects the unmarked terminals in $J_i$
to the attachment points $\{r\}\cup(J_i\cap Y_i)$ in the local graph.
As in~\Cref{alg:bounded}, we contract these attachment points to $q$.
Write $\phi^{(i)}_{J_i}(Y_i)$ for the minimum cost of such a purchase and
$c^{(i)}_{J_i}=\phi^{(i)}_{J_i}(\varnothing)$. Both costs are zero if $J_i$ is empty.

For each edge of $G$ of cost less than $A$, fix a path of the same cost
along comb edges. We will use the same paths to expand edges in the purchases
and in the returned tree.

\begin{lemma}\label{lem:comb-projection}
    For every group $J$ and marked set $Y$,
    \[
        \phi_J(Y)=\sum_{i=1}^m\phi^{(i)}_{J_i}(Y_i)
        \qquad\text{and}\qquad
        c_J=\sum_{i=1}^m c^{(i)}_{J_i}.
    \]
    Moreover, in any minimum purchase for $J$, we can replace the edges of cost
    $A$ by spokes and expand all remaining edges to obtain minimum local purchases.
\end{lemma}
\begin{proof}
    Taking the union of minimum local purchases in $G$ gives
    $\phi_J(Y)\le\sum_i\phi^{(i)}_{J_i}(Y_i)$.

    Conversely, take any minimum purchase in $G$ after contracting the attachment
    points to $q$. Delete its $b$ edges of cost $A$. Each of the $b$ components
    away from $q$ must contain a terminal of $J\setminus Y$.
    Otherwise, we could discard the components with no such terminal and join
    each remaining component away from $q$ to $r$ by a spoke to one of its
    required terminals. This would use fewer than $b$ spokes and reduce the cost.

    Thus we can replace the deleted edges by $b$ such spokes at the same cost.
    Expand the remaining edges along the fixed paths. The local graphs meet
    only at $q$, so the edges in each give a feasible local purchase.
    Their total cost is at most $\phi_J(Y)$, proving equality.
    In particular, every local purchase is minimum, and no expansion creates
    a repeated edge or a cycle, since all costs are positive.
    Taking $Y=\varnothing$ gives the identity for $c_J$.
\end{proof}

\paragraph{Projecting the LP.}
In copy $i$, use~\Cref{eq:group-lp} with terminal set $U_i$ and costs $c^{(i)}$.
Project a global solution onto $U_i$ by replacing each group $J$ by $J_i$,
discarding empty groups and adding the weights of identical groups.
Every terminal in $U_i$ still has total weight one.
For each local group $B$, both $\mu(B)$ and $\sigma(B)$ are unchanged,
since $J\cap B=J_i\cap B$.

Conversely, the union of feasible local solutions is feasible globally.
If $B$ meets two copies, it meets groups of total weight at least one in
each, so $\mu(B)\ge2$. By~\Cref{lem:comb-projection}, the global objective
is the sum of the local objectives. Hence every global optimum projects to
an optimum in each copy.

\begin{lemma}\label{lem:comb-lines}
    In each copy $i\ge2$, every group of positive weight in a local optimum
    consists of all the terminals of an ordinary line.
\end{lemma}
\begin{proof}
    A whole ordinary comb and one spoke cost $4h_0-1+A$.
    We show that every group costs at least
    \[
        4+\frac{A-1}{h_0}
    \]
    per terminal, with equality only for a whole ordinary line.

    Delete $r$ from a minimum local tree for a group.
    Each remaining component contains at least one required terminal and
    was joined to $r$ by exactly one spoke. Consider a component with $j$
    required terminals, counting the spoke in its cost.
    If $j=1$, the spoke alone costs $A>4+(A-1)/h_0$.
    If $j\ge2$, we need at least $j$ arms and $j-1$ path edges.
    Indeed, contracting all arms leaves the $j$ terminals distinct, since
    each path vertex has only one arm. This gives a cost of at least
    \[
        A+3j+(j-1)=4j+A-1.
    \]
    For $2\le j\le h_0$, this proves the bound. Equality requires $j=h_0$,
    no partition arm and no change of line, since changing lines at a
    terminal requires an extra arm.

    If $j>h_0$, a change of line is unavoidable. The extra arm raises the
    bound to $4j+A+2$. Since $j\le h<3h_0/2$ and $A<7$, we have
    \[
        A+2>\tfrac32(A-1)>j\frac{A-1}{h_0}.
    \]
    Thus equality for a group requires a single whole ordinary line,
    as two such components would exceed the group size bound.

    It remains to see that the LP can attain this cost per terminal.
    Give every ordinary line weight $1/D$. Each terminal then has total
    weight one. All terminals of the same point lie on the same lines,
    so if $B$ consists of terminals of one point, $\mu(B)=\sigma(B)=1$.
    If $B$ meets exactly two points, $\mu(B)+\sigma(B)=2$ by inclusion-exclusion.
    If $B$ meets at least three points, choose three of them.
    Each pair lies on at most one common line, so $\mu(B)\ge3-3/D\ge2$.

    This solution is feasible and attains the lower bound
    \[
        \sum_J c^{(i)}_J x_J
        \ge \left(4+\frac{A-1}{h_0}\right)\sum_J |J|x_J
        = \left(4+\frac{A-1}{h_0}\right)N .
    \]
    Hence every group of positive weight in any optimum attains equality.
\end{proof}

\subsection{From purchases to the returned tree}\label{sec:comb-locality}

Fix an optimal LP solution and any order of its groups of positive weight.
Consider any copy $i\ge2$. By~\Cref{lem:comb-lines}, each group that meets
this copy projects to an ordinary line there. The first group projecting to
a line $C$ marks all its terminals, so later purchases for $C$ cost zero in
this copy. Order the ordinary lines of each layer by their first appearances.
Append any lines that never appear, in any order. Since every terminal in
the copy has total weight one, all are already marked when we append these lines.

Apply~\Cref{lem:comb-projection} to each purchase and let $W_i$ be the
total cost of the resulting local purchases in copy $i$.
We will show that every subtree of the union spanning $R$ costs at least
$\sum_{i=2}^m W_i$. The key is that a minimum local purchase for one line
cannot use another line's edges.

\begin{lemma}\label{lem:comb-locality}
    In copy $i\ge2$, every minimum local purchase for an ordinary line $C$
    uses only the path and arms of $C$ and spokes to terminals of $C$.
\end{lemma}
\begin{proof}
    Restore the attachment points of a minimum local purchase.
    This gives a forest with one attachment point in each nontrivial component.
    Orient its edges towards that attachment point.

    Suppose the purchase uses edges outside the stated set.
    Split these edges into pieces at $r$ and at every terminal of $C$,
    so each such vertex is a leaf in each piece that contains it.
    Call these leaves the boundary of the piece. No other vertex can be
    a leaf, since we could delete its incident edge.
    Each piece therefore has at least two boundary vertices.
    Following the orientation within the piece always leads to the same
    boundary vertex. The other boundary vertices are unmarked terminals
    of $C$ whose paths to the attachment point use the piece.
    We can replace the piece by joining each of these terminals directly
    to $r$ with a spoke. We show that this is strictly cheaper.

    Let $j$ count the boundary terminals of $C$ in the piece.
    Suppose first that the piece contains no terminal outside $C$ except
    possibly $r$. It cannot reach $r$, since we excluded the spokes to $C$.
    Thus the piece lies on a single other comb, and its $j\ge2$ boundary
    terminals all belong to the unique point the two lines share.
    Their arms are at least five positions apart, so the piece costs at least
    \[
        3j+5(j-1)>A(j-1),
    \]
    whereas $j-1$ spokes suffice.

    Now suppose the piece contains a terminal outside $C$ other than $r$.
    Split the piece further at all such terminals. Each resulting portion
    incident to $k\ge1$ terminals of $C$ lies on a single other comb and
    reaches at least one terminal outside $C$.
    For $k=1$, this requires two arms and a path edge, of cost at least seven.
    For $k\ge2$, the spacing of the $k$ arms gives a cost of at least
    \[
        3(k+1)+5(k-1)\ge7k.
    \]
    These portions are edge-disjoint and account for all $j$ boundary
    terminals of $C$. Since only $r$ can be another boundary vertex,
    $j\ge1$ and at most $j$ spokes suffice. The piece costs at least
    $7j>Aj$, again contradicting minimality.
\end{proof}

\begin{lemma}\label{lem:comb-output}
    Every tree $T_{\rm out}$ spanning $R$ in the union of the purchases satisfies
    \[
        c(T_{\rm out})\ge\sum_{i=2}^m W_i .
    \]
\end{lemma}
\begin{proof}
    Delete the edges of cost $A$ from $T_{\rm out}$ and expand the remaining
    edges along the fixed paths in the combs. For $i\ge2$, let $F_i$ be the
    resulting subgraph in copy $i$, including isolated terminals.
    Let $b_i$ count the components of $F_i$ that contain a terminal.

    Expansion can merge components but cannot separate them.
    Counting also the component containing $r$ in copy $1$, we have at least
    $1+\sum_{i=2}^m b_i$ components. We must therefore have deleted at least
    $\sum_{i=2}^m b_i$ edges of the tree. Since expansion does not increase cost,
    \[
        c(T_{\rm out})\ge\sum_{i=2}^m \big(c(F_i)+A b_i\big).
    \]

    To prove $W_i\le c(F_i)+A b_i$, we reconstruct feasible local purchases
    from $F_i$ using just $b_i$ spokes.
    Reveal the ordinary lines in order of first appearance, appending
    unused lines as before. On each line $C$,
    take the edges of $F_i$ on its path and arms, together with all terminals
    of $C$, even those isolated on this line.
    By~\Cref{lem:comb-projection,lem:comb-locality}, every such edge comes
    from the minimum local purchase at the first appearance of $C$.
    In particular, these steps reveal all of $F_i$.

    Each connected piece revealed on $C$ can meet the earlier lines only at
    previously marked terminals. It contains at most one such terminal, since a path
    between two of them would form a cycle after contraction to $q$ in the
    local purchase for $C$.

    Consider each piece containing a newly marked terminal.
    If the piece contains a previously marked terminal, it already connects
    its new terminals to an attachment point. Otherwise it starts a new
    component, and we add a spoke to any one of its terminals. This includes
    the case of an isolated new terminal.

    Later pieces can never merge two components, since each meets at most
    one earlier terminal. Thus exactly $b_i$ pieces start components
    containing terminals. These purchases use each edge of $F_i$ at most
    once and exactly $b_i$ spokes, as required.
\end{proof}

\subsection{The cost of a packet}\label{sec:comb-packet}

Fix a copy $i\ge2$. From now on we consider only ordinary lines and their packets.
All $g$ terminals of a point are marked together, when we process the first
line containing that point.
Thus, just before we process a line, the same set of positions is unmarked
in each of the $g$ periods of a packet $P$. Write $S_P\subseteq\{1,\ldots,5\}$
for this set. Equivalently, $S_P$ gives the positions of the points appearing
for the first time in the order of the lines of their layer.

\paragraph{Separating the packets.}
By~\Cref{lem:comb-locality}, each local purchase uses only its own comb
and spokes to its terminals. A spoke to a marked member of the line would
be a loop after contraction, so every purchased spoke goes to a newly marked
terminal. We therefore buy at most $N$ spokes. Keeping the purchases fixed,
raise the spoke price from $A$ to seven. This adds at most $\delta N$.

Cut each comb path between consecutive packets and connect the two end
vertices of each packet path to $r$ for free.
Let $K_P$ be the minimum cost of connecting all unmarked terminals of $P$
to $r$ or to marked terminals of $P$, using only its path, its arms,
the free connections and its spokes at price seven.
Any path that leaves $P$ along the comb first reaches a free end.
Thus restricting the purchases to the packets gives
\begin{equation}\label{eq:comb-packets}
    \sum_{P\text{ in copy }i} K_P\le W_i+\delta N .
\end{equation}

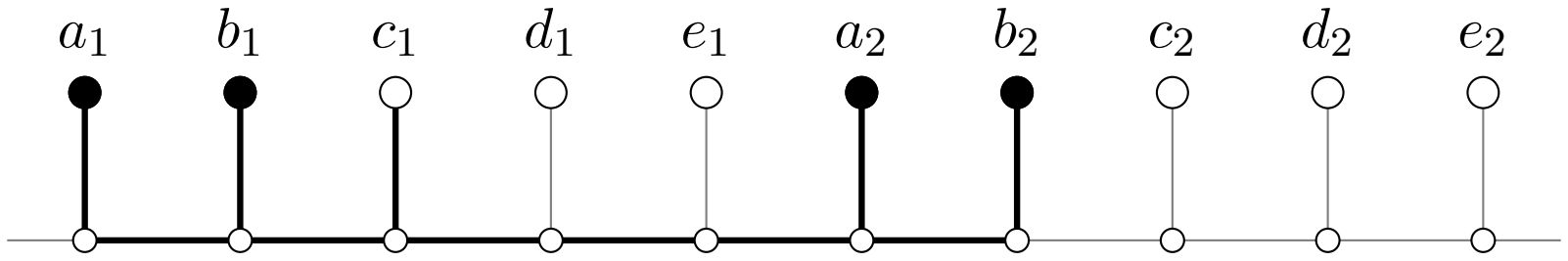
\begin{figure}[ht]
    \centering
    \begin{tikzpicture}[x=1.05cm,y=1cm,
        gate/.style={circle,draw,fill=white,inner sep=0pt,minimum size=4.5pt},
        term/.style={circle,draw,fill=white,inner sep=0pt,minimum size=6pt}]
        \draw[gray] (-.5,0) -- (9.5,0);
        \foreach \i in {0,...,9} \draw[gray] (\i,0) -- (\i,1);
        \draw[very thick] (0,0) -- (6,0);
        \foreach \i in {0,1,2,5,6} \draw[very thick] (\i,0) -- (\i,1);
        \foreach \i/\t in {0/a_1,1/b_1,2/c_1,3/d_1,4/e_1,5/a_2,6/b_2,7/c_2,8/d_2,9/e_2}{
            \node[gate] at (\i,0) {};
            \node[term,label=above:{$\t$}] at (\i,1) {};
        }
        \foreach \i in {0,1,5,6} \node[term,fill=black] at (\i,1) {};
    \end{tikzpicture}
    \caption{Two periods with $a,b$ unmarked (black) and $c,d,e$ marked.
    The thick edges connect the four unmarked terminals to $c_1$.
    They cost $5\cdot3+6=21$, or $21/2$ per period.}
    \label{fig:comb-periods}
\end{figure}

We now bound $K_P$ from below. In each period we charge three per unmarked
terminal for its arm, then an extra amount for connecting these arms.
The table gives the charges per period. We write the total as $20f(S)$,
since a full period has five arms of cost three and five path edges
when we count the edge to the next period. Adjacency is cyclic, so positions
$1$ and $5$ are adjacent. See~\Cref{fig:comb-periods} for the adjacent pair.
\[
    \begin{array}{c|ccccccc}
        S & \varnothing & |S|=1 & \text{adjacent pair} & \text{other pair}
          & |S|=3 & |S|=4 & |S|=5 \\ \hline
        \text{extra charge} & 0 & 4 & 9/2 & 5 & 5 & 5 & 5\\
        20f(S) & 0 & 7 & 21/2 & 11 & 14 & 17 & 20
    \end{array}
\]
In particular, $0\le f\le1$ and $f$ is increasing under inclusion.

\begin{lemma}\label{lem:comb-packet}
    If $S_P\ne\varnothing$, then $K_P\ge20g f(S_P)-8$.
\end{lemma}
\begin{proof}
    Write $S=S_P$. We distribute the extra charge in the table among the
    unmarked terminals of each period, giving each at most four.
    If an unmarked terminal's arm is absent, its spoke costs seven and covers
    both the initial three and its extra charge.

    For the other terminals, consider the components of the purchased path
    edges, including isolated path vertices. Fix a component with $j\ge1$
    unmarked terminals attached by their arms. Those arms pay the initial
    $3j$. The path edges pay at least the \emph{span}, the distance along
    the path from the first of these $j$ positions to the last.
    Unless the component contains a free end, it must also use an arm to a
    marked terminal or a spoke at one of the $j$ unmarked terminals.
    Either costs at least three more.

    We show that this covers all extra charges, with a possible shortfall
    of at most four for a component containing a free end.

    \smallskip
    \noindent\emph{One unmarked position.}
    Charge four more to each unmarked terminal. The span is at least $5(j-1)$,
    enough to cover $4j-4$ even at a free end.
    For $j\ge2$, we have $5(j-1)+3\ge4j$.
    For $j=1$ without a free end, reaching a marked arm requires at least one
    path edge in addition to the arm, and a spoke costs seven.

    \smallskip
    \noindent\emph{Two adjacent unmarked positions.}
    Charge $9/4$ more to each unmarked terminal.
    The gaps between successive unmarked positions alternate between one and
    four. Thus for $j=1,2,3,4$ the span is at least $0,1,5,6$, respectively.
    Every two additional terminals increase this lower bound by five and
    the charge by only $9/2$.
    Even at a free end the shortfall is at most $9/2-1=7/2$.
    For $j\ge3$, the span plus three suffices, since $5+3\ge 27/4$
    and $6+3=9$.

    Without a free end, three suffices for $j=1$. For $j=2$ we need $9/2$,
    so only a span of one needs attention. In that case there is no marked
    position in the span. We must pay for at least one more path edge to
    reach a marked arm, or use a spoke.

    \smallskip
    \noindent\emph{All other nonempty sets.}
    Charge each unmarked terminal the distance to the next unmarked position,
    continuing the pattern periodically past the end of the packet.
    These distances sum to five per period, and each is at most three.
    All but the last of the $j$ distances fit in the span, even if some
    intervening unmarked terminals use only their spokes.
    The last is covered by the additional arm or spoke unless the component
    contains a free end.

    \smallskip
    At most two components contain a free end. Subtracting at most four for
    each from the total charge over the $g$ periods proves the lemma.
\end{proof}

\paragraph{Where the constant comes from.}
A layer contains $gL$ terminals. Dividing the packet charges by $4gL$,
the cost of four per terminal, gives
\[
    \frac{20g}{4gL}\sum_P f(S_P)=\frac5L\sum_P f(S_P).
\]
At most $L$ packets have a nonempty $S_P$, since each point appears for the
first time only once. Thus the loss from the free ends after this division
is at most $8L/(4gL)=2/g$.

To see what value to expect for the sum, fix an order of the lines and
imagine placing the points randomly. Measure time so that by time $t$
we have processed a fraction $t/D$ of the lines. For a point on the next
line to be unmarked, its other $D-1$ occurrences must all avoid this prefix.
If the occurrences were independent, this would have probability
$(1-t/D)^{D-1}$, close to $e^{-t}$ for large $D$.
In a time interval of length $dt$ we process $(L/D)\,dt$ lines, each with
$D/5$ packets. Thus the factor $5/L$ in the sum cancels the number of
packets per unit time.

Let $F(p)=\EE[f(S)]$ when each of the five positions belongs to $S$
independently with probability $p$. The calculation above suggests the
integral of $F(e^{-t})$. Write $\bar f_j$ for the average of $f$ over sets
of size $j$. For instance, five of the ten pairs are adjacent, so
$\bar f_2=(21/2+11)/40=43/80$.
Substituting $p=e^{-t}$ and using
$\binom{5}{j}\int_0^1p^{j-1}(1-p)^{5-j}\,dp=1/j$ gives
\begin{align}
    \int_0^\infty F(e^{-t})\,dt
    &=\sum_{j=1}^5 \bar f_j \binom{5}{j}
        \int_0^1 p^{j-1}(1-p)^{5-j}\,dp
      =\sum_{j=1}^5\frac{\bar f_j}{j} \notag\\
    &=\frac7{20}+\frac{43}{160}+\frac7{30}+\frac{17}{80}+\frac15
      =\frac{607}{480}. \label{eq:comb-integral}
\end{align}
We next show that one choice of the lines gives essentially this lower
bound for every processing order.

\subsection{One incidence pattern for all orders}\label{sec:comb-orders}

We choose both the points on each line and their order along it.
The same choices must work for every order in which the lines are processed.

\begin{lemma}\label{lem:comb-orders}
    For every $\zeta>0$, there are a positive multiple $D$ of five, an integer $L$,
    and a system of ordered lines as in~\Cref{sec:comb-construction} such that
    every permutation of the lines satisfies
    \[
        \frac5L\sum_P f(S_P)\ge\frac{607}{480}-\zeta .
    \]
    The sum is over the packets in one layer, and $S_P$ consists of the positions
    in $P$ whose points occur for the first time in the permutation.
\end{lemma}
\begin{proof}
    We choose the lines at random. To handle all permutations at once,
    we group consecutive lines into batches. If a point occurs more than
    once in the first batch in which it appears, we ignore it.
    This gives a lower bound that depends only on the set of lines in each
    batch. There are few enough choices of these sets for a union bound.

    \smallskip
    \noindent\emph{The random lines.}
    Give each of $L$ lines $D$ ordered slots and each of $L$ points $D$
    distinguishable copies. Match the $LD$ copies uniformly at random to the
    slots. Divide each line into consecutive blocks of five slots, one per packet.
    For now a point may occur twice on a line, and two lines may share
    several points. We will remove these defects at the end.

    Fix a time step $\Delta>0$ and a positive integer $k$ with $T=k\Delta<D$.
    Fix disjoint sets $B_1,\ldots,B_k$ of lines, each of size
    $b=\floor{\Delta L/D}$. These are the first $k$ batches of a permutation.
    A slot in batch $B_j$ counts if it is the only occurrence of its point
    in $B_1\cup\cdots\cup B_j$. For each packet $P$ in these batches,
    let $S'_P$ be the set of its positions that count, and put
    \[
        Z=\sum_{P\text{ in the first }k\text{ batches}} f(S'_P).
    \]
    In every permutation starting with these batches in order, $S'_P\subseteq S_P$
    regardless of the order within each batch. Hence $\sum_P f(S_P)\ge Z$.
    By symmetry, $\EE Z$ is the same for every choice of the batches.

    \smallskip
    \noindent\emph{The expected charge.}
    Fix $D$ and let $L$ tend to infinity. The five slots of a packet in $B_j$
    contain distinct points with probability tending to one. Conditional on
    five distinct points, their other $5(D-1)$ copies occupy a uniform sample
    of the remaining slots without replacement.
    The first $j$ batches occupy a fraction tending to $j\Delta/D$ of the slots.
    Since the sample size is fixed, the events that the sampled slots
    lie in these batches become independent in the limit.
    A position counts if all $D-1$ other
    copies of its point avoid the first $j$ batches. Thus in the limit
    the five positions count independently, each with probability
    \[
        p_j=(1-j\Delta/D)^{D-1}.
    \]
    Each batch contains $bD/5$ packets, so
    \begin{equation}\label{eq:comb-mean}
        \lim_{L\to\infty}\frac5L\EE Z
            =\sum_{j=1}^k\Delta F(p_j).
    \end{equation}

    \smallskip
    \noindent\emph{A simultaneous bound.}
    Interchanging the contents of two slots affects at most two points.
    Each point counts in at most one slot before the interchange and at
    most one afterwards. Since $0\le f\le1$, the change in $Z$ is at most four.

    Expose the $kbD\le TL$ slots in the batches one at a time.
    For any two possible choices at the next slot, interchanging those two
    copies pairs the completions of one choice with the completions of the other.
    Hence the conditional expectation of $Z$ changes by at most four at each step.
    For $\xi>0$, the Azuma--Hoeffding inequality gives
    \[
        \Pr\bigl(Z<\EE Z-\xi L\bigr)
        \le \exp\left(-\frac{\xi^2 L}{32T}\right).
    \]
    To specify the batches, we can first choose $kb$ lines and then assign
    each to one of $k$ batches. The number of choices is at most
    \[
        \binom{L}{kb}k^{kb}
        \le \left(\frac{ekL}{kb}\right)^{kb}
        \le \exp\left(\frac{TL}{D}\log\frac{eD}{\Delta}\right),
    \]
    since $kb\le TL/D$ and $x\log(ekL/x)$ is increasing for $0<x\le L$.
    For fixed $T,\Delta,\xi$, take $D$ large enough that
    $(T/D)\log(eD/\Delta)<\xi^2/(32T)$.
    A union bound shows that, with probability tending to one as $L$ grows,
    $Z\ge\EE Z-\xi L$ for every choice of batches.

    \smallskip
    \noindent\emph{Removing repeated incidences.}
    Form the bipartite multigraph with a vertex for each line and each point,
    and an edge for each matched slot and point copy.
    A repeated point on a line gives a parallel pair, and two lines sharing
    two distinct points give a four-cycle. Call either a defect.

    The expected number of defects is bounded in terms of $D$ alone.
    Indeed, for $s=2,4$ there are $O_D(L^s)$ choices of vertices, slots and
    point copies for a defect with $s$ edges. The probability of its specified
    matches is $1/((LD)(LD-1)\cdots(LD-s+1))$.
    By Markov's inequality, with probability tending to one there are at most
    $\sqrt L$ defects. Fix a matching with this property and the simultaneous bound.

    While a defect remains, choose an edge $uv$ of the defect, with $u$ a line.
    Choose an edge $xy$ of multiplicity one, with $x$ a line, whose endpoints
    are both at distance greater than three from $\{u,v\}$. Such an edge exists
    for large $L$, since the degrees are fixed and at most $2\sqrt L$ edges
    belong to parallel pairs. Interchange the contents of the two slots,
    replacing $uv,xy$ by $uy,xv$.

    A new parallel pair or four-cycle using only one new edge would give an
    old path of length one or three between its endpoints, contradicting
    the distance condition. A four-cycle using both new edges would require
    another edge $xy$. Thus each interchange removes at least one defect
    and creates none. After at most $\sqrt L$ interchanges we have the
    required lines. For every choice of batches, the loss in $Z$ is at most
    $4\sqrt L$. Consequently every permutation of the resulting lines satisfies
    \[
        \frac5L\sum_P f(S_P)
        \ge \frac5L\EE Z-5\xi-\frac{20}{\sqrt L},
    \]
    where the expectation is for the original random matching.

    \smallskip
    \noindent\emph{Choosing the parameters.}
    As $D$ grows through multiples of five, $p_j\to e^{-j\Delta}$.
    Thus the right side of~\eqref{eq:comb-mean} tends to the right Riemann
    sum for $F(e^{-t})$ on $[0,T]$. Since $F$ is increasing and takes values
    in $[0,1]$, this sum differs from the integral on $[0,T]$ by at most $\Delta$.
    Also $F(p)\le\Pr(S\ne\varnothing)\le5p$, so the integral beyond $T$
    is at most $5e^{-T}$.

    Choose $\Delta$, $T=k\Delta$ and $\xi$ so that
    $\Delta+5e^{-T}+5\xi<\zeta$.
    Then choose $D$ large enough for the union bound and the Riemann sum
    approximation, and finally $L$ large enough for~\eqref{eq:comb-mean}
    and the loss from removing defects. The result follows from~\eqref{eq:comb-integral}.
\end{proof}

\begin{proof}[Proof of \Cref{thm:comb}]
    Use the system of~\Cref{lem:comb-orders} in each layer.
    Whatever the order of the lines, at most $L$ packets per layer have
    $S_P\ne\varnothing$. Thus~\Cref{lem:comb-packet,lem:comb-orders} give,
    in each layer of copy $i\ge2$,
    \[
        \sum_P K_P
        \ge 20g\sum_P f(S_P)-8L
        \ge 4gL\left(\frac{607}{480}-\zeta-\frac2g\right).
    \]
    Summing over the $D$ layers and using~\eqref{eq:comb-packets} to restore
    the original spoke prices gives
    \[
        W_i\ge 4N\left(\frac{607}{480}-\zeta-\frac2g\right)-\delta N .
    \]
    By~\Cref{lem:comb-output}, the returned tree costs at least
    $\sum_{i=2}^m W_i$. Dividing by the upper bound on $\opt$
    in~\eqref{eq:comb-opt} gives
    \[
        \frac{c(T_{\rm out})}{\opt}
        \ge \left(1-\frac1m\right)
        \frac{4(607/480-\zeta-2/g)-\delta}
             {4+\delta+(A-1)/h_0}.
    \]
    Choose $\zeta>0$ and rational $\delta>0$ sufficiently small and $m$
    sufficiently large that the right side with $2/g$ and $(A-1)/h_0$
    omitted exceeds $607/480-\eps$.
    With $D,L$ fixed by~\Cref{lem:comb-orders}, $h$, $g$ and $h_0$ all tend
    to infinity as $\eta$ tends to zero. Thus for every sufficiently small
    $\eta>0$ the ratio is at least $607/480-\eps$.
\end{proof}

\end{document}